\documentclass[runningheads]{llncs}

\usepackage[T1]{fontenc}
\usepackage{xcolor}
\usepackage{graphicx}
\usepackage{colortbl}
\usepackage{subcaption}
\usepackage{todonotes}
\usepackage{booktabs}
\usepackage{tabularx}
\usepackage{longtable}
\usepackage{xspace}
\usepackage{booktabs}

\definecolor{thechosenone}{rgb}{0,0.1,0.5}

\usepackage{longtable}
\usepackage{hyperref}
\usepackage{amssymb,amsmath}
\usepackage{makecell}
\usepackage{mathtools}
\usepackage{bbm}
\usepackage{setspace}

\usepackage{tikz}
\usetikzlibrary{arrows,positioning}

\newdimen\prevdp
\def\leftlabel#1{\noalign{\prevdp=\prevdepth
   \kern-\prevdp\nointerlineskip\vbox to0pt{\vss\hbox{\ensuremath{#1}}}\kern\prevdp}}

\usepackage{url}

\usepackage{enumerate}

\newcommand{\OPT}{\ensuremath{\mathsf{OPT}}\xspace}

\let\oldlambda\lambda
\renewcommand{\lambda}{\ensuremath{\oldlambda}\xspace}
\let\oldalpha\alpha
\renewcommand{\alpha}{\ensuremath{\oldalpha}\xspace}
\let\oldDelta\Delta
\renewcommand{\Delta}{\ensuremath{\oldDelta}\xspace}

\usepackage{nicefrac}

\newcommand{\ignore}[1]{}

\renewcommand{\leq}{\leqslant}
\renewcommand{\geq}{\geqslant}

\usepackage{enumitem}
\setlist[enumerate]{labelwidth=!, labelindent=0pt}

\usepackage{rotating}
\usepackage{amssymb}
\usepackage{latexsym}
\usepackage{epsfig}
\usepackage{url}
\usepackage{caption}
\usepackage{subcaption}
\usepackage{array}
\usepackage{multirow}
\usepackage{enumerate}
\usepackage{pdflscape}
\usepackage{amsmath,graphicx,algorithm,algpseudocode,amsfonts}
\usepackage{epstopdf}
\usepackage{float}
\floatstyle{ruled}
\newfloat{Algorithms}{!thb}{lop}
\floatname{Algorithms}{Algorithm}

\allowdisplaybreaks[1]

\algnewcommand\algorithmicinput{\textbf{Input:}}
\algnewcommand\INPUT{\item[\algorithmicinput]}
\algnewcommand\algorithmicoutput{\textbf{Output:}}
\algnewcommand\OUTPUT{\item[\algorithmicoutput]}
\algnewcommand{\LineComment}[1]{\State \(\triangleright\) #1}

\usepackage{pifont}

\usepackage{mathtools}

\usepackage{algorithm}
\usepackage{algpseudocode}


\usepackage{comment}

\usepackage{cleveref}
\definecolor{cblue}{RGB}{0, 0, 128}
\crefname{theorem}{Theorem}{\bf Theorems}
\crefname{observation}{Observation}{\bf Observations}
\crefname{corollary}{Corollary}{\bf Corollary}
\crefname{lemma}{Lemma}{\bf Lemmata}
\crefname{corollary}{Corollary}{\bf Corollaries}
\crefname{proposition}{Proposition}{\bf Propositions}
\crefname{definition}{Definition}{\bf Definitions}
\crefname{claim}{Claim}{\bf Claims}
\crefname{reductionrule}{Reduction rule}{\bf Reduction rules}

\renewenvironment{proof}
{\par\noindent\textit{Proof.}\ }
{\hfill$\square$\par}

\definecolor{thechosenone}{rgb}{0,0.1,0.5}
\definecolor{lightgreen}{RGB}{180,230,180}
\definecolor{lightred}{RGB}{255,180,180}
\definecolor{lightredorangish}{RGB}{255,80,0}

\begin{document}

\title{On the Budgeted Maximum Monitoring Edge-Geodetic Set}

\titlerunning{On the Budgeted Maximum Monitoring Edge-Geodetic Set}

\author{%
Ashlesha Hota
}

\authorrunning{Ashlesha Hota}

\institute{%
Indian Institute of Technology Kharagpur, India
}

\maketitle

\begin{abstract}
We study \textsc{Budgeted Maximum Monitoring Edge-Geodetic Set}, a budgeted optimization variant of the \textsc{Monitoring Edge-Geodetic Set} problem in which vertices have positive costs, edges have nonnegative profits, and the objective is to select vertices within a given budget so as to maximize the total profit of the monitored edges.

We resolve an open question concerning the fixed-parameter tractability of classical MEG-set by establishing W[1]-hardness parameterized by treewidth. For the budgeted problem, we obtain a stronger hardness result: even with unit costs and profits, the problem is W[1]-hard parameterized by the combined parameters feedback vertex number, pathwidth, and budget on $2$-degenerate graphs. Furthermore, it is W[1]-hard parameterized by the budget even on split graphs of diameter two and graphs of maximum degree three. Together with polynomial-time solvability on graphs of
maximum degree at most two, the latter establishes a complexity dichotomy with respect to maximum degree.

On the algorithmic side, we develop a separator-based dynamic programming framework for arbitrary vertex costs and edge profits, yielding an exact pseudo-FPT algorithm and an FPT approximation scheme parameterized by treewidth and chordality. Despite the hardness with respect to treewidth, we obtain an exact algorithm running in $O(n^7(b+1)^2)$ and an FPTAS on graphs of treewidth at most two, where $b$ denotes the budget. In particular, this implies polynomial-time solvability of classical MEG-set on graphs of treewidth at most
two. Our key technical contribution is a compact representation of the monitoring information across separators, exploiting extremal relative distances and shortest-path connections through the opposite side. These results delineate the boundary
between tractability and intractability for budgeted edge monitoring while revealing new algorithmic and complexity properties of classical MEG-set itself.


\end{abstract}

\section{Introduction}
\label{sec:introduction}

Network monitoring is important in communication, transportation, and infrastructure networks, where failures may alter shortest-path distances. Foucaud et al.~\cite{Foucaud2023MEG} introduced the notion of a \textsc{monitoring edge-geodetic set} (MEG-set): a pair of vertices $x$ and $y$ monitors an edge $e$ if $e$ belongs to every shortest $x$--$y$ path, so the failure of $e$ necessarily increases their distance. A set $S$ is an MEG-set if every edge is monitored by some pair of vertices in $S$, and the classical problem asks for such a set of minimum cardinality. The original work studied this parameter on several graph classes, including trees, cycles, complete graphs, grids, and hypercubes~\cite{Foucaud2023MEG}.

The minimum-cardinality formulation assumes that the entire network must be monitored. In practice, however, monitoring locations may have different installation costs, while network links may differ in importance. For example, in a city transportation network, monitoring a major junction may be more expensive than monitoring a smaller intersection, while a bridge, tunnel, arterial road, or emergency route may be more critical than a local road. Under a limited budget, it is therefore natural to ask which monitoring locations should be selected so as to maximize the total importance of the monitored links.

Motivated by this setting, we study \textsc{Budgeted Maximum Monitoring Edge-Geodetic Set}, a weighted optimization generalization of the classical MEG-set problem. Each vertex $v$ has a positive cost $c(v)$, each edge $e$ has a nonnegative profit $p(e)$, and a budget $b$ is given. The objective is to choose a set $S$ of total cost at most $b$ maximizing the total profit of the edges monitored by $S$. The classical decision problem is recovered by assigning unit costs and unit profits, setting $b=k$, and requiring total profit $|E|$.

We settle the fixed-parameter tractability question for
classical \textsc{Monitoring Edge-Geodetic Set} parameterized by treewidth and establish a range of hardness and algorithmic results for its budgeted generalization. 
Our results reveal how the complexity of edge monitoring depends on graph structure, the available budget, and the requirement of monitoring all or only a subset of the edges. We establish new hardness results on restricted graph classes, investigate the parameterized complexity with respect to several natural structural and numerical parameters, and develop exact and approximation algorithms. 
Our results identify new boundaries between tractability and intractability and highlight the additional computational challenges arising from budget constraints and weighted objectives.
We next briefly review the relevant literature and then present the main contributions of our work.

\subsection{Related Work}
\label{subsec:related-work}

Geodetic sets were introduced by Harary et al.~\cite{harary1993geodetic},
and their edge analogue was studied by Atici~\cite{atici2003edge}
and Santhakumaran and John~\cite{santhakumaran2007edge}.
The parameterized complexity of \textsc{Geodetic Set} was investigated
by Kellerhals and Koana~\cite{kellerhals_et_al:LIPIcs.IPEC.2020.20},
who established several tractability and hardness results for
structural parameters. More recently,
Tale~\cite{tale:LIPIcs.IPEC.2025.28} proved that
\textsc{Geodetic Set} remains NP-hard even on graphs of constant
pathwidth and feedback vertex set number.

Motivated by network monitoring, Foucaud et al. introduced
distance-edge-monitoring sets~\cite{foucaud2022monitoring} and,
subsequently, monitoring edge-geodetic sets
(MEG-sets)~\cite{Foucaud2023MEG}. The latter notion requires both
endpoints of a monitoring pair to belong to the selected set.
Haslegrave~\cite{haslegrave2023monitoring} established the
NP-completeness of \textsc{MEG-Set} and investigated its behavior
under graph products. Dev et al.~\cite{dev2025monitoring} determined
the monitoring edge-geodetic number of several graph classes and
established NP-hardness even for graphs of maximum degree nine.
Das et al.~\cite{das2025monitoring} extended the notion to oriented
graphs by introducing monitoring arc-geodetic sets.

Several subsequent works investigated the structural and
algorithmic properties of MEG-sets. Foucaud et
al.~\cite{foucaud2025bounds} characterized vertices that belong
to every MEG-set, established extremal bounds, and obtained
polynomial-time algorithms for cographs, well-partitioned chordal
graphs, and proper interval graphs.
Chakraborty et al.~\cite{chakraborty2025distance} obtained improved
bounds on the monitoring edge-geodetic number in terms of the
cyclomatic number and the number of leaves, together with
polynomial-time solvability for graphs of bounded cyclomatic number.
Foucaud et al.~\cite{foucaud2026characterizing} subsequently
characterized optimal MEG-sets in distance-hereditary graphs,
$P_4$-sparse graphs, bipartite permutation graphs, and strongly
chordal graphs.

From an algorithmic perspective, Foucaud et
al.~\cite{meg-foucaud} established NP-hardness on
$2$-apex $3$-degenerate graphs, APX-hardness on $4$-degenerate
graphs, and a subexponential-time lower bound under the
Exponential Time Hypothesis. They also obtained a polynomial-time
algorithm for interval graphs and fixed-parameter algorithms
parameterized by clique-width plus diameter, and by treewidth
when restricted to chordal graphs. The latter result was
subsequently strengthened by Marcille and
Oijid~\cite{marcille2026algorithm}, who established that every
chordal graph admits a unique inclusion-minimal MEG-set and
obtained a polynomial-time algorithm for the entire class
of chordal graphs. More recently, Chakraborty et
al.~\cite{chakraborty2026model}, in a preprint on metric
extensions of monadic second-order logic, established
fixed-parameter tractability of \textsc{MEG-Set} parameterized
by geodesic clique-width.

The approximability of \textsc{MEG-Set} has also received
considerable attention. Colli~\cite{colli2025monitoring} presented
an $O(\sqrt{n\log n})$-approximation algorithm based on
\textsc{Set Cover}. Bil\`o et
al.~\cite{bilo_et_al:LIPIcs.ISAAC.2025.14} established logarithmic
inapproximability and obtained improved approximation guarantees
for graphs of bounded treewidth, planar graphs, and graphs of
bounded genus. In a recent preprint, Bil\`o et
al.~\cite{bilo2026improved} improved the approximation ratio for
general graphs to $O(n^{1/3}\log^{2/3} n)$, established stronger
inapproximability results under a quasi-polynomial-time complexity
assumption, and proved NP-hardness even on planar $2$-degenerate
graphs.

The generalized MEG-set problem considered by Bil\`o et
al.~\cite{bilo_et_al:LIPIcs.ISAAC.2025.14} is particularly
related to our work. Their formulation allows weighted shortest
paths, binary vertex costs, and a prescribed subset of edges
that must be monitored, with the objective of minimizing the
total cost of the selected vertices. In contrast, we consider
a budgeted maximization problem in which vertices have
positive integer selection costs, edges have nonnegative
integer profits, and the objective is to maximize the total
profit of monitored edges subject to a budget constraint.
Consequently, an optimal solution need not monitor every edge.

This distinction leads to substantially different computational
behavior. Although the classical minimum MEG-set problem is
polynomial-time solvable on trees and chordal graphs, we show
that its budgeted maximization counterpart is NP-hard even on
stars and remains computationally challenging on several
restricted graph classes. We complement these hardness results
with pseudo-polynomial, approximation, and parameterized
algorithms, thereby identifying structural and numerical
conditions under which budgeted edge-geodetic monitoring
becomes tractable.
\section{Overview of Results}
\label{sec:overview}

We establish that classical \textsc{Monitoring Edge-Geodetic Set}
is W[1]-hard parameterized by treewidth, resolving an open question
raised by Foucaud et al.~\cite{meg-foucaud}. For
\textsc{Budgeted Maximum Monitoring Edge-Geodetic Set}, we obtain
stronger parameterized hardness results, even on restricted graph
classes, together with exact and approximation algorithms under
suitable structural restrictions. Table~\ref{tab:results}
summarizes our results.

\begin{table}[ht]
\centering
\small
\caption{Summary of our results. Here $\mathrm{tw}$, $\ell$,
$\Delta(G)$, $\mathrm{fvs}$, $\mathrm{pw}$, and $b$ denote
treewidth, chordality, maximum degree, feedback vertex number,
pathwidth, and budget, respectively.}
\label{tab:results}
\begin{tabularx}{\linewidth}{@{}p{.34\linewidth}X@{}}
\toprule
Graph class/Parameter & Result \\
\midrule
\multicolumn{2}{@{}l}{\textit{Classical MEG-set}}\\
\midrule
Treewidth
& W[1]-hard
(Theorem~\ref{thm:classical-meg-tw-hardness})\\

$\mathrm{tw}\leq 2$
& Exact algorithm running in $O(n^7)$
(Corollary~\ref{cor:classical})\\
\midrule
\multicolumn{2}{@{}l}{\textit{Budgeted MEG-set: Hardness (unit costs and profits)}}\\
\midrule
Split graphs of diameter two
& NP-complete and W[1]-hard parameterized by $b$
(Theorem~\ref{thm:meg-split})\\

$\Delta(G)\leq 3$
& NP-complete and W[1]-hard parameterized by $b$
(Theorem~\ref{thm:meg-subcubic})\\

$2$-degenerate graphs
& W[1]-hard parameterized by
$\mathrm{fvs}+\mathrm{pw}+b$, and hence by $\mathrm{tw}+b$
(Theorem~\ref{thm:meg-fvs})\\
\midrule
\multicolumn{2}{@{}l}{\textit{Budgeted MEG-set: Algorithms (arbitrary costs and profits)}}\\
\midrule
Treewidth and chordality
& Exact algorithm in $f(\mathrm{tw},\ell)(b+1)^2|I|^{O(1)}$ time
(Theorem~\ref{thm:meg-chord})\\

$\mathrm{tw}\leq 2$
& Exact algorithm using $O(n^7(b+1)^2)$ arithmetic operations
(Theorem~\ref{thm:meg-tw-two})\\

$\mathrm{tw}\leq 2$
& FPTAS (Theorem~\ref{thm:meg-scaling})\\

Treewidth and chordality
& $(1-\varepsilon)$-approximation in
$f(\mathrm{tw},\ell)|I|^{O(1)}(1/\varepsilon)^{O(1)}$ time
(Theorem~\ref{thm:meg-scaling})\\
\midrule
\multicolumn{2}{@{}l}{\textit{Budgeted MEG-set: Consequences}}\\
\midrule
$\Delta(G)\leq 2$
& Polynomial-time solvable for unit costs and profits
(Corollary~\ref{cor:meg-degree})\\

Treewidth and chordality
& FPT parameterized by $\mathrm{tw}+\ell$ for unit costs
and arbitrary profits
(Theorem~\ref{thm:meg-chord})\\
\bottomrule
\end{tabularx}
\end{table}

\paragraph{Classical MEG-set.}
Foucaud et al.~\cite{meg-foucaud} asked whether classical MEG-set
admits a fixed-parameter algorithm parameterized by treewidth.
We answer this question negatively, unless
$\mathrm{FPT}=\mathrm{W[1]}$, by establishing W[1]-hardness
with respect to treewidth (Theorem~\ref{thm:classical-meg-tw-hardness}).
Our reduction starts from the unweighted $(k,r)$-Center problem,
whose W[1]-hardness with respect to the combined feedback vertex
number and solution size was established by
Katsikarelis et al.~\cite{katsikarelis_et_al:LIPIcs.ISAAC.2017.50}.
We introduce an intermediate terminal-visibility condition that
encodes the distance constraints of $(k,r)$-Center and subsequently
translate these conditions into edge-monitoring requirements.
Both constructions preserve bounded treewidth. On the positive
side, we establish that classical MEG-set admits a polynomial-time
algorithm on graphs of treewidth at most two
(Corollary~\ref{cor:classical}).

\paragraph{Hardness of budgeted MEG-set.}
While classical MEG-set is polynomial-time solvable on split
graphs~\cite{foucaud2025bounds}, we show that its budgeted
generalization is NP-complete and W[1]-hard parameterized by
the budget $b$, even on split graphs of diameter two with unit
vertex costs and edge profits (Theorem~\ref{thm:meg-split}).
The reduction encodes pairwise compatibility through the number
of common neighbors of two nonadjacent vertices. We further
establish NP-completeness and W[1]-hardness parameterized by $b$
on graphs of maximum degree three
(Theorem~\ref{thm:meg-subcubic}). In this reduction, sufficiently
long paths ensure that the loss resulting from an incompatible
pair exceeds the total contribution of shared edges. Together
with our polynomial-time algorithm for graphs of maximum degree
at most two, this establishes a complexity dichotomy with respect
to maximum degree for the unit-cost, unit-profit problem
(Corollary~\ref{cor:meg-degree}).

We strengthen our treewidth hardness result for the budgeted
problem by showing that it remains W[1]-hard parameterized by
$\mathrm{fvs}+\mathrm{pw}+b$, even on $2$-degenerate graphs
(Theorem~\ref{thm:meg-fvs}). Our reduction uses distances to
enforce consistency between selected vertices: compatible
candidates have a unique shortest path, whereas incompatible
candidates admit edge-disjoint shortest paths. Sharing the
vertices used to enforce consistency allows us to bound both
the feedback vertex number and pathwidth in terms of the source
parameter. Consequently, the budgeted problem is W[1]-hard
even when parameterized jointly by treewidth and budget.
Unlike the hardness result for classical MEG-set, this
reduction also bounds the size of the selected vertex set
in terms of the source parameter.

\paragraph{Algorithms for bounded treewidth and chordality.}
Foucaud et al.~\cite{meg-foucaud} established fixed-parameter
tractability of classical MEG-set on chordal graphs parameterized
by treewidth, exploiting tree decompositions whose bags are
cliques. We extend the algorithmic treatment to graphs of bounded
chordality and to the budgeted problem with arbitrary vertex costs
and edge profits. Our dynamic programming framework stores relative
distance profiles of selected vertices with respect to a boundary,
together with information accounting for shortest paths that leave
and re-enter one side of the boundary
(Lemma~\ref{lem:meg-summary}). Using structural properties of
minimal triangulations, we bound the relevant distances in terms
of chordality. This yields an exact algorithm running in
$f(\mathrm{tw},\ell)(b+1)^2|I|^{O(1)}$ time
(Theorem~\ref{thm:meg-chord}). In particular, for unit vertex
costs and arbitrary edge profits, the problem is FPT parameterized
by $\mathrm{tw}+\ell$, although neither parameter alone suffices
for fixed-parameter tractability unless $\mathrm{FPT}=\mathrm{W[1]}$.

\paragraph{Algorithms for graphs of treewidth at most two.}
We remove the dependence on chordality for graphs of treewidth
at most two. Although the distance between the vertices of a
two-vertex separator can be arbitrarily large, we show that
the minimum and maximum differences between the distances of
selected vertices to the separator vertices suffice to determine
monitoring by pairs on opposite sides of the separator
(Lemma~\ref{lem:meg-extrema}). Combining this observation with
our dynamic programming framework yields an exact algorithm
using $O(n^7(b+1)^2)$ arithmetic operations
(Theorem~\ref{thm:meg-tw-two}). Consequently, the problem is
polynomial-time solvable for unit vertex costs and arbitrary
edge profits. Since classical MEG-set is a special case of
the budgeted decision problem, we also obtain a polynomial-time
algorithm for classical MEG-set on this graph class.

\paragraph{Approximation algorithms.}
Using profit scaling, we obtain an FPTAS for the budgeted
problem with arbitrary vertex costs and edge profits on graphs
of treewidth at most two. More generally, we obtain a
$(1-\varepsilon)$-approximation algorithm running in
$f(\mathrm{tw},\ell)|I|^{O(1)}(1/\varepsilon)^{O(1)}$ time
(Theorem~\ref{thm:meg-scaling}), eliminating the
pseudo-polynomial dependence on the budget.
\section{Preliminaries}
\label{sec:preliminaries}

We consider finite, simple, undirected and connected graphs. Let 
\(G=(V,E)\) be a graph with vertex set \(V=V(G)\) and edge set 
\(E=E(G)\). We write \(n=|V|\) and \(m=|E|\). For a vertex 
\(v\in V\), the open neighborhood of \(v\) is 
\(N_G(v)=\{u\in V:uv\in E\}\), and the degree of \(v\) is 
\(d_G(v)=|N_G(v)|\). The maximum degree of \(G\) is denoted by 
\(\Delta(G)=\max_{v\in V}d_G(v)\). When the graph is clear from 
the context, we simply write \(N(v)\) and \(d(v)\). A graph has 
\emph{bounded degree} if there exists a fixed constant 
\(\delta\) such that \(\Delta(G)\leq \delta\). A graph is 
\emph{$k$-degenerate} if every nonempty subgraph of $G$ contains 
a vertex of degree at most $k$.

A path between vertices \(u,v\in V\) is called a \(u\)--\(v\) 
path. Its length is the number of edges it contains. The distance 
between \(u\) and \(v\), denoted by \(d_G(u,v)\), is the minimum 
length of a \(u\)--\(v\) path in \(G\). A \(u\)--\(v\) path of 
length \(d_G(u,v)\) is called a \emph{shortest path} or a 
\emph{geodesic} between \(u\) and \(v\). When the underlying 
graph is clear from the context, we simply write $d(u,v)$.
The diameter of \(G\) is 
\(\operatorname{diam}(G)=\max_{u,v\in V}d_G(u,v)\). For an 
edge \(e\in E\), we denote by \(G-e\) the graph obtained from 
\(G\) by deleting \(e\). For a set \(X\subseteq V\), we denote 
by \(G[X]\) the subgraph of \(G\) induced by \(X\), and by 
\(G-X\) the graph obtained from \(G\) by deleting all vertices 
in \(X\) and their incident edges. If there is no path between 
\(u\) and \(v\), we define \(d_G(u,v)=\infty\). For any set 
$X$, we denote by $\binom{X}{2}$ the set of all unordered 
pairs of distinct elements of $X$.

A set \(X\subseteq V\) is a \emph{clique} if every two distinct 
vertices in \(X\) are adjacent, and an \emph{independent set} 
if no two distinct vertices in \(X\) are adjacent. The maximum 
cardinality of a clique in $G$ is called the \emph{clique number} 
of $G$ and is denoted by $\omega(G)$. A 
\emph{chord} of a cycle is an edge joining two nonconsecutive 
vertices of the cycle. A graph is \emph{chordal} if every 
cycle of length at least four has a chord. Equivalently, a 
graph is chordal if it contains no induced cycle of length 
at least four. The \emph{chordality} of $G$, denoted by 
$\ell(G)$, is the maximum length of an induced cycle in $G$. 
If $G$ is a forest, we define $\ell(G)=0$. In particular, 
a graph $G$ is chordal if and only if $\ell(G)\leq 3$.
A graph is a \emph{split graph} if its vertex 
set can be partitioned into a clique \(C\) and an independent 
set \(J\). In particular, every split graph is chordal.

For two distinct vertices $u,v\in V$, a set 
$A\subseteq V\setminus\{u,v\}$ is called a $u$--$v$ 
\emph{separator} if $u$ and $v$ belong to different connected 
components of $G-A$. A $u$--$v$ separator $A$ is 
\emph{minimal} if no proper subset of $A$ is a $u$--$v$ 
separator. A set $A\subseteq V$ is called a \emph{minimal 
separator} of $G$ if there exist two vertices $u,v\in V\setminus A$ 
such that $A$ is a minimal $u$--$v$ separator.

A \emph{triangulation} of a graph $G=(V,E)$ is a chordal 
graph $H=(V,F)$ such that $E\subseteq F$. The edges in 
$F\setminus E$ are called \emph{fill edges}. A triangulation 
$H=(V,F)$ of $G$ is called a \emph{minimal triangulation} 
if there exists no chordal graph $H'=(V,F')$ such that 
$E\subseteq F'\subsetneq F$.

A vertex \(v\in V\) is a \emph{cut vertex} if deleting \(v\) 
increases the number of connected components of the graph. 
A \emph{block} of a connected graph is a maximal subgraph 
that is either a maximal \(2\)-connected subgraph or consists 
of a bridge together with its two endpoints. A \emph{block 
graph} is a graph in which every block is a clique. 
Equivalently, a connected graph is a block graph if every 
maximal \(2\)-connected subgraph is a clique.

A set \(X\subseteq V\) is a \emph{feedback vertex set} of 
\(G\) if \(G-X\) is a forest. The \emph{feedback vertex 
number} of \(G\), denoted by \(\operatorname{fvs}(G)\), is 
the minimum cardinality of a feedback vertex set of \(G\), 
that is,
\[
\operatorname{fvs}(G)
=
\min\{|X|:X\subseteq V,\ G-X\text{ is a forest}\}.
\]

A \emph{tree decomposition} of a graph \(G\) is a pair 
\((T,\mathcal{X})\), where \(T\) is a tree and 
\(\mathcal{X}=\{X_i:i\in V(T)\}\) is a family of subsets of 
\(V(G)\), called \emph{bags}, satisfying the following 
conditions: every vertex of \(G\) belongs to at least one 
bag; for every edge \(uv\in E(G)\), there is a bag containing 
both \(u\) and \(v\); and, for every vertex \(v\in V(G)\), 
the set \(\{i\in V(T):v\in X_i\}\) induces a connected 
subtree of \(T\). The width of a tree decomposition is 
\(\max_{i\in V(T)}|X_i|-1\). The \emph{treewidth} of \(G\), 
denoted by \(\operatorname{tw}(G)\), is the minimum width 
over all tree decompositions of \(G\). In particular, every 
nontrivial tree has treewidth one.

A \emph{path decomposition} of a graph $G$ is a tree 
decomposition $(T,\mathcal{X})$ in which $T$ is a path. 
The \emph{pathwidth} of $G$, denoted by 
$\operatorname{pw}(G)$, is the minimum width over all 
path decompositions of $G$. Since every path decomposition 
is also a tree decomposition, we have 
$\operatorname{tw}(G)\leq\operatorname{pw}(G)$.

A tree decomposition $(T,\mathcal{X})$ of a chordal graph 
$G$ in which the bags are precisely the maximal cliques 
of $G$ is called a \emph{clique tree} of $G$. Every chordal 
graph admits a clique tree. In particular, for a chordal 
graph $G$, we have $\operatorname{tw}(G)=\omega(G)-1$.

Throughout the paper, when the underlying graph is clear 
from the context, we write $\mathrm{tw}$, $\mathrm{pw}$, 
$\mathrm{fvs}$, and $\ell$ to denote its treewidth, pathwidth, 
feedback vertex number, and chordality, respectively.

We next recall the monitoring notion used throughout the 
paper. Let \(S\subseteq V\). An edge \(e\in E\) is 
\emph{monitored by \(S\)} if there exist two distinct 
vertices \(x,y\in S\) such that \(e\) belongs to every 
shortest \(x\)--\(y\) path in \(G\). Equivalently, \(e\) is 
monitored by the pair \(x,y\) if 
\(d_{G-e}(x,y)>d_G(x,y)\). We denote the set of edges 
monitored by the pair $x,y$ by
\[
M_G(x,y)=
\{e\in E:d_{G-e}(x,y)>d_G(x,y)\}.
\]
We denote the set of edges monitored by \(S\) by
\[
M_G(S)=
\{e\in E:\text{there exist distinct }x,y\in S
\text{ such that }e
\text{ belongs to every shortest }x\text{--}y
\text{ path}\}.
\]
Equivalently,
\[
M_G(S)=
\bigcup_{\{x,y\}\in\binom{S}{2}}M_G(x,y).
\]
When the underlying graph is clear, we write \(M(S)\) 
instead of \(M_G(S)\), and $M(x,y)$ instead of $M_G(x,y)$.
A set $S\subseteq V$ is a \emph{monitoring edge-geodetic 
set} (MEG-set) of $G$ if $M_G(S)=E(G)$.

We now introduce the budgeted optimization problem studied 
in this paper. Each vertex represents a possible location 
at which a monitoring device can be installed, while each 
edge carries a profit representing the importance of 
monitoring that edge. The objective is to choose monitoring 
vertices subject to a budget constraint so as to maximize 
the total profit of the monitored edges.

\begin{definition}[\textsc{Budgeted Maximum Monitoring 
Edge-Geodetic Set}]
\label{def:budgeted-meg}
Let \(G=(V,E)\) be a connected graph. Each vertex \(v\in V\) 
has a positive integer cost \(c(v)\in\mathbb{N}\), and each 
edge \(e\in E\) has a nonnegative integer profit 
\(p(e)\in\mathbb{N}_0\). Let \(b\in\mathbb{N}\) be the 
available budget.

For \(S\subseteq V\), let \(c(S)=\sum_{v\in S}c(v)\), and 
for \(F\subseteq E\), let \(p(F)=\sum_{e\in F}p(e)\). 
The \textsc{Budgeted Maximum Monitoring Edge-Geodetic Set} 
problem asks for a set \(S\subseteq V\) with \(c(S)\leq b\) 
maximizing \(p(M_G(S))\). Equivalently, the objective is
\[
\operatorname{OPT}(G,c,p,b)
=
\max\bigl\{p(M_G(S)):S\subseteq V,\ c(S)\leq b\bigr\}.
\]
\end{definition}

Thus, unlike the classical \textsc{Monitoring Edge-Geodetic 
Set} problem, which asks for a small set of vertices 
monitoring all edges, \textsc{Budgeted Maximum Monitoring 
Edge-Geodetic Set} permits only monitoring sets whose total 
cost is at most \(b\) and seeks to maximize the total profit 
of the edges that are monitored.

For complexity and hardness results, we use the following 
decision version of the problem.

\begin{definition}[\textsc{Budgeted Maximum Monitoring 
Edge-Geodetic Set} (Decision Version)]
\label{def:budgeted-meg-decision}
An instance consists of a connected graph \(G=(V,E)\), a 
positive integer cost \(c(v)\) for every vertex \(v\in V\), 
a nonnegative integer profit \(p(e)\) for every edge 
\(e\in E\), a budget \(b\in\mathbb{N}\), and a target profit 
\(q\in\mathbb{N}_0\).

The question is whether there exists a set \(S\subseteq V\) 
such that \(c(S)\leq b\) and \(p(M_G(S))\geq q\).
\end{definition}

Unless explicitly stated otherwise, statements concerning 
NP-hardness, NP-completeness, or parameterized hardness 
refer to the decision version of \textsc{Budgeted Maximum 
Monitoring Edge-Geodetic Set}. Algorithmic and approximation 
results refer to the optimization version.

When all vertex costs are one, the budget constraint 
reduces to \(|S|\leq b\). When all edge profits are one, 
the objective \(p(M_G(S))\) is simply the number of 
monitored edges. Thus the unit-cost, unit-profit case asks 
for at most \(b\) monitoring vertices that monitor as many 
edges as possible. The decision version additionally 
specifies a target \(q\) and asks whether 
\(\operatorname{OPT}\geq q\).

Let $I$ denote an instance of the problem and $|I|$ denote 
its binary encoding length. An algorithm is called 
\emph{fixed-parameter tractable} (FPT) with respect to a 
parameter $k$ if its running time is $f(k)|I|^{O(1)}$, for 
some computable function $f$. By an exact pseudo-FPT 
algorithm for a parameter \(k\) we 
mean an exact algorithm running in 
\(f(k)(b+1)^{O(1)}|I|^{O(1)}\) time, for some computable 
function \(f\). With unit costs we may replace \(b\) by 
\(\min\{b,n\}\). For arbitrary costs the numerical dependence 
is significant. For example, given positive 
\textsc{Subset Sum} items \(a_1,\ldots,a_r\) and target \(t\), 
take a star with leaf costs and incident profits \(2a_i\), 
a dummy leaf of cost one and profit zero, and center cost 
\(2t+2\). Put \(b=2t+1\) and \(q=2t\). A subset of sum \(t\) 
together with the dummy leaf attains \(q\). Conversely, 
every profitable monitored edge requires its leaf to be 
selected, so the sum of selected item costs is even and 
lies in \([2t,2t+1]\). Hence, the sum of selected item 
costs is exactly \(2t\), yielding a solution to the 
\textsc{Subset Sum} instance.

Consequently, the decision version of \textsc{Budgeted 
Maximum Monitoring Edge-Geodetic Set} is weakly NP-hard 
even on stars, and hence on graphs of treewidth one and 
feedback vertex number zero.

For a maximization problem, a $(1-\varepsilon)$-approximation 
algorithm, where $0<\varepsilon<1$, returns a feasible 
solution whose objective value is at least 
$(1-\varepsilon)\operatorname{OPT}$. A \emph{fully polynomial-time 
approximation scheme} (FPTAS) is an algorithm that, for every 
$0<\varepsilon<1$, returns a $(1-\varepsilon)$-approximate 
solution in time polynomial in $|I|$ and $1/\varepsilon$. 
A \emph{parameterized approximation scheme} with respect 
to a parameter $k$ returns a $(1-\varepsilon)$-approximate 
solution in $f(k,\varepsilon)|I|^{O(1)}$ time, for some 
computable function $f$.
\section{Hardness for Classical MEG-Set}
\label{sec:classical-hardness}

We establish W[1]-hardness of classical
\textsc{Monitoring Edge-Geodetic Set} parameterized by
treewidth. Our reduction starts from unweighted
$(k,r)$-\textsc{Center}, in which the task is to select
at most $k$ vertices such that every vertex is at distance
at most $r$ from a selected vertex. Katsikarelis et
al.~\cite{katsikarelis2019structural} established the W[1]-hardness
of this problem parameterized by the combined feedback
vertex number and solution size. For completeness, we
give a modification of their weighted construction that
explicitly ensures coverage of all subdivision vertices
while preserving the relevant structural parameters.
We subsequently encode the distance constraints through
an auxiliary terminal-visibility condition and translate
this condition into the requirement of monitoring
designated edges.

\begin{proposition}
\label{prop:unweighted-center}
Unweighted $(k,r)$-\textsc{Center} is W[1]-hard
parameterized by $\mathrm{fvs}+k$, even on graphs
obtained from subdivisions of graphs of vertex cover
number at most $4k$ by attaching pendant paths.
\end{proposition}

\begin{proof}
We use the weighted construction of Katsikarelis et
al.~\cite{katsikarelis2019structural} from
\textsc{Multicolored Independent Set}. Let $J_0$ be the
edge-weighted graph produced by their reduction, let
$k$ be the number of color classes, and let $r=4n$,
where $n$ denotes the number of vertices in each color
class. We recall the properties of their construction
needed in the following argument. For each color class
$i\in[k]$, there is a nonempty set $P_i$ of candidate
vertices and two distinct guard vertices $g_i^1,g_i^2$,
each adjacent precisely to the vertices of $P_i$ by
edges of weight $r$. The candidate sets are pairwise
disjoint, all edge weights are positive integers at
most $r$, and the underlying graph has a vertex cover
of size at most $4k$. Moreover, the source instance
admits a multicolored independent set if and only if
$J_0$ admits a weighted $(k,r)$-center.

Construct an unweighted graph $J'$ by replacing every
edge of weight $w$ in $J_0$ by a path of length $w$,
using mutually disjoint sets of new internal vertices.
For every original vertex $v\in V(J_0)$, attach to $v$
a pendant path of length $r$ with new endpoint $v^*$.
Let $J$ denote the resulting graph and set $R=2r$.
By construction, distances between original vertices
in $J$ coincide with their weighted distances in $J_0$.

Suppose first that $J_0$ admits a weighted $(k,r)$-center
$S$. Every original vertex is at distance at most $r$
from $S$. Every subdivision vertex belongs to a path
of length at most $r$ whose endpoints are original
vertices, and hence is at distance at most $2r$ from
$S$. Similarly, every vertex on the pendant path
attached to an original vertex $v$ is at distance at
most $r+d_{J_0}(v,S)\leq 2r$ from $S$. Consequently,
$S$ is a $(k,R)$-center of $J$.

Conversely, suppose that $J$ admits a $(k,R)$-center
$S$ with $|S|\leq k$. We may assume that
$S\subseteq V(J')$. Indeed, any selected vertex on a
pendant path can be replaced by its attachment vertex
without increasing its distance to any vertex outside
that path, while all vertices of the path remain within
distance $r$ of the replacement vertex. Removing
duplicates if necessary does not increase the size of
the solution. For every original vertex $v$, the
pendant endpoint $v^*$ must be covered. Since every
path from $S$ to $v^*$ passes through $v$, we obtain
\[
    d_{J'}(v,S)+r=d_J(v^*,S)\leq 2r.
\]
Thus every original vertex, including every guard
vertex, is at distance at most $r$ from $S$ in $J'$.

It remains to show that subdivision vertices cannot
provide additional choices of centers. For any two
guards belonging to distinct color classes, their
distance in $J'$ is strictly greater than $2r$.
Indeed, every path between them must first traverse
a path of length $r$ to a candidate of the first
class, subsequently travel between distinct candidates,
and finally traverse a path of length $r$ to the
second guard. Hence no vertex can be within distance
$r$ of guards belonging to two distinct color classes.
Since there are $k$ color classes and at most $k$
selected vertices, exactly one selected vertex must
cover both guards of each color class.

For every $i\in[k]$, the distance between $g_i^1$ and
$g_i^2$ is exactly $2r$, and every shortest path
between them consists of two paths of length $r$
meeting at a common candidate vertex in $P_i$.
A vertex within distance $r$ of both guards must
therefore be the midpoint of such a shortest path.
Consequently, it belongs to $P_i$. It follows that
$S$ consists of exactly one original candidate vertex
from each color class. Since all original vertices
are within distance $r$ of $S$ and their distances
are preserved by subdivision, $S$ is a weighted
$(k,r)$-center of $J_0$.

Finally, let $Q$ be the vertex cover of $J_0$ of size
at most $4k$. Deleting $Q$ from $J'$ leaves a forest,
since every original edge has at least one endpoint
in $Q$ and the subdivision paths are internally
vertex-disjoint. Attaching pendant paths creates no
cycles. Therefore,
\[
    \mathrm{fvs}(J)\leq |Q|\leq 4k.
\]
The construction is polynomial in the size of the
source instance, since $r=4n$ and every edge weight
is at most $r$. Together with the correctness of the
weighted reduction, this establishes W[1]-hardness
parameterized by $\mathrm{fvs}+k$.
\end{proof}

For a connected graph $H$ and a set of terminals $A\subseteq V(H)$, we say that a vertex $x\in V(H)$ \emph{sees} a terminal $a\in A$ if no shortest $x$--$a$ path contains a terminal of $A\setminus\{a\}$. Equivalently, $x$ sees $a$ if
\[
d_H(x,a)<d_H(x,z)+d_H(z,a)
\qquad\text{for every }z\in A\setminus\{a\}.
\]
In particular, a terminal sees itself but sees no other terminal. The following lemma relates this condition to the unweighted center problem.

\begin{lemma}
\label{lem:terminal-center}
Given an instance $(J,k,r)$ of unweighted \textsc{$(k,r)$-Center} with $V(J)\neq\emptyset$ and $k,r\geq1$, one can construct in polynomial time a connected graph $H$ with at least two vertices and a nonempty terminal set $A\subseteq V(H)$ such that $J$ has a $(k,r)$-center if and only if some set of at most $k$ vertices of $H$ collectively sees every terminal of $A$. Moreover,
\[
\operatorname{tw}(H)\leq\max\{\operatorname{tw}(J)+1,2\}.
\]
\end{lemma}

\begin{proof}
We may cap $r$ at $|V(J)|$, as no finite distance in $J$ exceeds $|V(J)|-1$. Let $L=r+2$. Starting with $J$, introduce a new vertex $z$ and a new vertex $a_v$ for every $v\in V(J)$. Add paths of length $L$ between $v$ and $z$ and between $v$ and $a_v$, and a path of length $r+1$ between $z$ and $a_v$, for each $v\in V(J)$. All these paths have mutually disjoint interiors consisting of new vertices. Set $A=\{z\}\cup\{a_v:v\in V(J)\}$. The resulting graph $H$ is connected and has polynomial size.

We first characterize the terminals seen by an original vertex $v\in V(J)$. The first terminal reached by any path from $v$ is at distance at least $L$, and any two distinct terminals are at distance at least $r+1$: a path connecting them must either traverse one of the newly added $z$--$a_u$ paths or pass between terminals through original vertices. Since the direct $v$--$z$ path has length $L$, every original vertex sees $z$. For $u\in V(J)$, the shortest $v$--$a_u$ path avoiding every other terminal has length $d_J(v,u)+L$, with infinity representing the absence of such a path. Indeed, it must reach $a_u$ through the path attached to $u$, and before reaching $u$ it cannot leave $J$ without visiting another terminal or repeating a vertex. On the other hand, every $v$--$a_u$ path containing another terminal has length at least $L+r+1$, and this bound is attained by following the paths from $v$ to $z$ and from $z$ to $a_u$. Consequently,
\[
v\text{ sees }a_u
\quad\Longleftrightarrow\quad
d_J(v,u)+L<L+r+1
\quad\Longleftrightarrow\quad d_J(v,u)\leq r.
\]
It follows that any $(k,r)$-center of $J$ collectively sees every terminal of $A$.

For the converse, we show that any vertex $x\in V(H)$ can be replaced by an original vertex that sees every terminal seen by $x$. An original vertex needs no replacement. If $x$ is internal to a path from an original vertex $v$ to $z$ or to $a_v$, set $t$ to be its distance from $v$ along that path. Suppose $x$ sees $a_u$, excluding the case $u=v$ when $x$ lies on the $v$--$a_v$ path. A shortest $x$--$a_u$ path must avoid other terminals, and therefore must first reach $v$, then travel within $J$ to $u$, and finally follow the $u$--$a_u$ path. Its length is $t+d_J(v,u)+L$. There is also an $x$--$a_u$ walk of length $t+L+r+1$ through $v$ and $z$. Since $x$ sees $a_u$, this walk must be strictly longer than the shortest $x$--$a_u$ path; otherwise it would itself be a shortest path containing the distinct terminal $z$. Thus $d_J(v,u)\leq r$, so $v$ sees $a_u$. The excluded terminal $a_v$ and the terminal $z$ are both seen by $v$. If $x$ lies internally on a $z$--$a_v$ path, it can see only $z$ and $a_v$, since every path to any other terminal meets one of those two terminals first. Both are seen by $v$. Finally, if $x$ is a terminal, it sees only itself; it can be replaced by $v$ if $x=a_v$, and by any original vertex if $x=z$. Hence any set of at most $k$ vertices collectively seeing $A$ can be replaced by at most $k$ original vertices collectively seeing $A$. By the established characterization, these original vertices constitute a $(k,r)$-center of $J$.

To bound the treewidth, take a tree decomposition of $J$ and add $z$ to every bag. For each original vertex $v$, attach a bag $\{v,z,a_v\}$ to a bag containing $v$ and $z$. Each newly introduced path has its two endpoints together in this new bag and can be accommodated by attaching a chain of bags of size at most three. Explicitly, for a path $w_0,w_1,\ldots,w_\ell$, attach the bag $\{w_0,w_{\ell-1},w_\ell\}$ to the bag containing both endpoints and continue with bags $\{w_0,w_{i-1},w_i\}$ for $i=\ell-1,\ldots,2$, in this order. This covers all edges and preserves the connectedness of the bags containing each vertex. The width is at most $\max\{\operatorname{tw}(J)+1,2\}$, as required.
\end{proof}

The next lemma converts terminal visibility into edge monitoring. The construction uses two copies of the auxiliary graph and attaches pendant vertices to force the monitoring of every edge except for a prescribed family of terminal edges.

\begin{lemma}
\label{lem:terminal-monitoring}
Given a connected graph $H$ with $N=|V(H)|\geq2$ and a nonempty terminal set $A\subseteq V(H)$, one can construct in polynomial time a graph $G$ such that, for every nonnegative integer $k$, $G$ admits an MEG-set of size at most $3N+k$ if and only if there is a set of at most $k$ vertices of $H$ collectively seeing every terminal of $A$. Moreover,
\[
\operatorname{tw}(G)\leq\max\{2\operatorname{tw}(H)+1,3\}.
\]
\end{lemma}

\begin{proof}
Construct $G$ from two disjoint copies of $H$, denoted by $H$ and $H'$, where $v'$ denotes the copy of $v\in V(H)$ in $H'$. For every $v\in V(H)$, introduce new vertices $p_v,q_v$ and a path $v,p_v,q_v,v'$. For every terminal $a\in A$, add the edge $e_a=aa'$. Finally, attach a distinct pendant vertex to each of $p_v,q_v,v'$ for every $v\in V(H)$, and let $F$ be the set of these $3N$ pendant vertices. We call the edges $e_a$ terminal edges. Every MEG-set of $G$ contains $F$, since a pendant edge can belong to a shortest path only if its pendant endpoint is an endpoint of that path.

The set $F$ monitors every nonterminal edge. Each pendant edge is monitored by its pendant endpoint and any other vertex of $F$. The edges $p_vq_v$, $q_vv'$, and the edges of $H'$ are monitored by the corresponding pairs of pendant vertices adjacent to their endpoints. For each edge $uv\in E(H)$, the pendant vertices attached to $p_u$ and $p_v$ have a unique shortest path whose portion between $p_u$ and $p_v$ is $p_u,u,v,p_v$. Indeed, $p_u$ and $p_v$ have distance three, and no other path of length three connects them, as their nonpendant neighbors are respectively $u,q_u$ and $v,q_v$. Thus these pairs also monitor each edge of $H$ and each edge $vp_v$, since every vertex of the connected graph $H$ has a neighbor.

We show that $F$ monitors no terminal edge. It suffices to consider the paths between the attachment vertices of pairs of leaves. Project each of $v,p_v,q_v,v'$ onto $v\in V(H)$. An edge within either copy of $H$ is called horizontal, and an edge joining vertices associated with the same original vertex is called vertical. A walk between attachment vertices associated with $u$ and $v$ must contain at least $d_H(u,v)$ horizontal edges. Let $R$ denote an attachment vertex in $H'$. For each unordered combination of attachment types, the following table gives a value $\delta$ such that there is a walk of length at most $d_H(u,v)+\delta$ avoiding all terminal edges:
\[
\begin{array}{c|cccccc}
\text{Types} &(p,p)&(q,q)&(p,q)&(p,R)&(q,R)&(R,R)\\
\hline
\delta &2&2&3&2&1&0
\end{array}
\]
The first walk can use $H$, while all the others can use $H'$. In contrast, any path using a terminal edge must contain at least one vertical edge for the terminal edge itself, an additional vertical edge if its first attachment vertex is of type $p$ or $q$, and another if its last attachment vertex is of either of those types. In all six cases this lower bound, together with the horizontal-edge bound, is at least the length of the corresponding terminal-edge-avoiding walk. Therefore, between any pair of attachment vertices there exists a shortest path avoiding all terminal edges. Extending it at the two ends to the respective pendant vertices proves that no terminal edge is monitored by $F$.

We may normalize any MEG-set $S$ by removing all its vertices of types $p_v,q_v,v'$. Indeed, each such vertex $w$ has an adjacent pendant vertex $f_w\in F\subseteq S$. For any $y\in S\setminus\{w,f_w\}$, the shortest $f_w$--$y$ paths are precisely the shortest $w$--$y$ paths preceded by $f_ww$. Hence every edge monitored by the pair $w,y$ is also monitored by the pair $f_w,y$. The pair $w,f_w$ monitors only its pendant edge, which is already monitored by $F$. Applying this argument successively yields an MEG-set of the form $F\cup X$ for some $X\subseteq V(H)$, without increasing its size. Moreover, no pair of vertices of $X$ monitors a terminal edge: for $x,y\in V(H)$, a shortest path within $H$ has length $d_H(x,y)$, and the projection shows that no shorter path can exist in $G$.

It remains to characterize the terminal edges monitored by pairs consisting of an original vertex and a pendant vertex. Fix $x\in V(H)$ and $a\in A$. We have $d_G(x,a')=d_H(x,a)+1$: the upper bound follows by using $e_a$, and the lower bound follows from the projection and the need to use at least one vertical edge. Every shortest $x$--$a'$ path consequently uses exactly one vertical edge, which must be a terminal edge $zz'$ for a terminal $z$ on a shortest $x$--$a$ path in $H$. If $x$ sees $a$, necessarily $z=a$, so $x$ and the pendant vertex adjacent to $a'$ monitor $e_a$. Conversely, suppose $x$ does not see $a$ and let $f\in F$. If a shortest $x$--$f$ path contains $e_a$, it must traverse this edge from $a$ to $a'$. Indeed, a shortest path from $x$ to any original vertex $a$ has length $d_H(x,a)$ and is contained entirely in $H$, by the projection bound; traversing $e_a$ in the reverse direction would contradict this fact for the prefix ending at $a$. The prefix ending at $a'$ thus has length $d_H(x,a)+1$. Since $x$ does not see $a$, there is a shortest $x$--$a$ path in $H$ passing through a different terminal $z\in A\setminus\{a\}$. Replacing the prefix by the corresponding route from $x$ to $z$ in $H$, across $zz'$, and from $z'$ to $a'$ in $H'$ preserves its length and avoids $e_a$. Appending the original suffix yields a walk of length $d_G(x,f)$ that avoids $e_a$; such a walk is a shortest path. Consequently, $x,f$ cannot monitor $e_a$. Together, these observations show that $F\cup X$ is an MEG-set if and only if every terminal of $A$ is seen by some vertex of $X$. Since $|F|=3N$, this proves the asserted equivalence of solution sizes.

For the width bound, take a tree decomposition of $H$ and replace every bag $B$ by $B\cup\{v':v\in B\}$, which includes both copies of every vertex and covers the terminal edges. For each $v$, attach a bag $\{v,v',p_v,q_v\}$ to any bag containing $v$ and $v'$, and attach a two-vertex bag for each pendant edge to a bag containing its nonpendant endpoint. This is a tree decomposition of $G$ of width at most $\max\{2\operatorname{tw}(H)+1,3\}$. The construction has linear size in $|V(H)|+|E(H)|$ and is therefore polynomial.
\end{proof}

\begin{theorem}
\label{thm:classical-meg-tw-hardness}
\textsc{Monitoring Edge-Geodetic Set} is W[1]-hard parameterized by the treewidth of the input graph.
\end{theorem}

\begin{proof}
We reduce from unweighted $(k,r)$-\textsc{Center},
which is W[1]-hard parameterized by
$\mathrm{fvs}(J)+k$ by
Proposition~\ref{prop:unweighted-center}. We may restrict to nonempty input graphs and $k,r\geq1$, since the other cases are polynomial-time solvable and can be mapped to fixed yes- or no-instances. Given such an instance $(J,k,r)$, apply Lemma~\ref{lem:terminal-center} to construct $(H,A)$, and then apply Lemma~\ref{lem:terminal-monitoring} to construct $G$. Set the target solution size to $k'=3|V(H)|+k$. By the two lemmas, $J$ admits a $(k,r)$-center if and only if some set of at most $k$ vertices of $H$ collectively sees every terminal of $A$, which holds if and only if $G$ admits an MEG-set of size at most $k'$. Both constructions take polynomial time. Moreover,
\[
\begin{aligned}
\operatorname{tw}(G)
&\leq\max\{2\operatorname{tw}(H)+1,3\}\\
&\leq\max\{2\operatorname{tw}(J)+3,5\}\\
&\leq\max\{2\operatorname{fvs}(J)+5,5\},
\end{aligned}
\]
where the last inequality follows from $\operatorname{tw}(J)\leq\operatorname{fvs}(J)+1$. The treewidth of the output graph is therefore bounded by a function of the source parameter, establishing W[1]-hardness.
\end{proof}

Theorem~\ref{thm:classical-meg-tw-hardness} rules out an FPT algorithm parameterized by treewidth alone unless $\mathrm{FPT}=\mathrm{W[1]}$. In the following section, we obtain this stronger type of hardness result for the budgeted maximization problem.

\section{Hardness for Unit Costs and Unit Profits}
\label{sec:hardness}

In this section, we establish hardness results for \textsc{Budgeted Maximum Monitoring Edge-Geodetic Set} even when all vertex costs and edge profits are one. We first show that the decision problem is NP-complete and W[1]-hard parameterized by the budget on split graphs of diameter two and on graphs of maximum degree three. We then establish W[1]-hardness for the combined parameter consisting of the feedback vertex number, pathwidth, and budget. Throughout this section, the budget constraint is $|S|\leq b$, and the objective is to decide whether $|M_G(S)|\geq q$. The problem belongs to NP: given $S\subseteq V(G)$, we can determine whether an edge $e$ is monitored by testing whether $d_{G-e}(x,y)>d_G(x,y)$ for some distinct $x,y\in S$, interpreting the distance between disconnected vertices as infinity. This allows both the budget and the target profit to be verified in polynomial time.

We make two observations used throughout the reductions. A pair of vertices monitors every edge of its unique shortest path, whereas a pair admitting two edge-disjoint shortest paths monitors no edge. Moreover, if $X\subseteq V(G)$ is a set of candidates such that $|M_G(x,y)|\leq L$ for every distinct $x,y\in X$, then every $S\subseteq X$ with $|S|\leq b$ satisfies
\begin{equation}
\label{eq:meg-pair-bound}
|M_G(S)|\leq
\sum_{\{x,y\}\in\binom{S}{2}}|M_G(x,y)|
\leq L\binom{|S|}{2}\leq L\binom{b}{2}.
\end{equation}
For $L>0$ and $b\geq 2$, attaining the upper bound forces $|S|=b$ and every pair in $S$ to monitor exactly $L$ edges; furthermore, the sets of edges monitored by distinct pairs must be pairwise disjoint. Conversely, these conditions are sufficient to attain the upper bound. We use this observation to encode pairwise compatibility in the split-graph and structural-parameter reductions, and a related counting argument to handle the overlap between monitored paths in the bounded-degree reduction.

\subsection{Split Graphs of Diameter Two}

Foucaud et al.~\cite{foucaud2025bounds} showed that a minimum MEG-set of a split graph can be computed in polynomial time. In contrast, we show that the budgeted version is W[1]-hard even on split graphs of diameter two. Our reduction encodes adjacency in a source graph by controlling the number of common neighbors of two nonadjacent vertices in a split graph, thereby determining whether they have a unique shortest path.

\begin{theorem}
\label{thm:meg-split}
\textsc{Budgeted Maximum Monitoring Edge-Geodetic Set} is NP-complete and W[1]-hard parameterized by the budget $b$, even when the input graph is a split graph of diameter two and all vertex costs and edge profits are one.
\end{theorem}

\begin{proof}
We give a reduction from \textsc{Clique}, which is NP-complete and W[1]-complete parameterized by the desired clique size~\cite{meg-cygan}. Let $(H,k)$ be an instance with $2\leq k\leq |V(H)|$. For each $v\in V(H)$, introduce a vertex $x_v$, and let $X=\{x_v:v\in V(H)\}$ be an independent set. For every unordered pair $\{u,v\}\in\binom{V(H)}{2}$, introduce one common neighbor of $x_u$ and $x_v$ if $uv\in E(H)$, and two common neighbors otherwise. Each of these new vertices is adjacent to precisely $x_u$ and $x_v$ in $X$. In addition, introduce two private neighbors of each $x_v$, each adjacent to $x_v$ and no other vertex of $X$. Let $C$ be the set of all newly introduced vertices, and make $C$ a clique. This completes the construction of $G$. Set $b=k$ and $q=2\binom{k}{2}$, and assign unit costs and unit profits. By construction, every two distinct vertices of $X$ have a common neighbor, and each vertex of $X$ has a neighbor in $C$. Hence every pair of vertices is at distance at most two. Since $X$ is an independent set of size at least two, $G$ is a split graph of diameter exactly two.

We now characterize the edges monitored by pairs of vertices. For distinct $x_u,x_v\in X$, the shortest paths have length two. If $uv\in E(H)$, the common neighbor is unique, and consequently both edges of the unique shortest path are monitored. If $uv\notin E(H)$, the two common neighbors give edge-disjoint shortest paths, so no edge is monitored. Thus
\[
|M_G(x_u,x_v)|=
\begin{cases}
2, & \text{if }uv\in E(H),\\
0, & \text{otherwise}.
\end{cases}
\]
For a pair containing a vertex of $C$, adjacency implies that exactly the joining edge is monitored. Otherwise, the pair consists of a vertex $x_v\in X$ and a nonneighbor $w\in C$. The two private neighbors of $x_v$ are both adjacent to $w$, yielding two edge-disjoint shortest paths of length two and hence no monitored edge. It follows that every pair of vertices of $G$ monitors at most two edges, with equality precisely for pairs of vertices of $X$ representing adjacent vertices of $H$.

Suppose that $H$ contains a clique $K$ of size $k$. The set $S=\{x_v:v\in K\}$ has size $k$, and each pair in $S$ monitors the two edges incident to the common neighbor introduced specifically for that pair. These edge sets are pairwise disjoint because different pairs have different common neighbors. Hence $|M_G(S)|=2\binom{k}{2}=q$. Conversely, suppose that $S\subseteq V(G)$ satisfies $|S|\leq k$ and $|M_G(S)|\geq q$. Applying~\eqref{eq:meg-pair-bound} with $X=V(G)$ and $L=2$, we obtain $|S|=k$, and every pair in $S$ must monitor exactly two edges. Our characterization of such pairs, together with $k\geq 2$, implies that $S\subseteq X$ and that $\{v:x_v\in S\}$ is a clique of size $k$ in $H$. The construction has $O(|V(H)|^2)$ vertices and polynomially many edges, and the budget $b=k$ preserves the source parameter. Therefore, the reduction establishes NP-hardness and W[1]-hardness; membership in NP was established at the beginning of the section.
\end{proof}

Since split graphs are chordal, Theorem~\ref{thm:meg-split} has the following immediate consequence. This contrasts with the polynomial-time algorithm for the classical minimum MEG-set problem on chordal graphs~\cite{marcille2026algorithm} and shows that bounding diameter and chordality simultaneously is insufficient for fixed-parameter tractability with respect to the budget.

\begin{corollary}
\label{cor:meg-chordal}
\textsc{Budgeted Maximum Monitoring Edge-Geodetic Set} is NP-complete and W[1]-hard parameterized by $b$, even on chordal graphs of diameter two with unit vertex costs and unit edge profits.
\end{corollary}

\subsection{Graphs of Maximum Degree Three}

The construction in Theorem~\ref{thm:meg-split} uses vertices of unbounded degree. To obtain hardness on graphs of maximum degree three, we replace the candidate vertices by bounded-degree structures and use long pendant paths to restrict the effective choice of monitoring vertices. The use of pendant vertices to force selections is familiar from the classical MEG-set problem, since a leaf belongs to every MEG-set that monitors the entire graph~\cite{dev2025monitoring,foucaud2025bounds}. This property does not directly apply to the budgeted problem, where edges may remain unmonitored. The following lemma adapts the idea to a maximization setting by making the contribution of each occupied pendant path larger than the total number of edges in the original graph. We use this construction both here and in the subsequent structural-parameter reduction.

\begin{lemma}
\label{lem:meg-force}
Let $G_0$ be a connected graph, let $X\subseteq V(G_0)$, and let $2\leq r\leq |X|$. Let $\lambda=|E(G_0)|+1$. For each $x\in X$, attach a path $Q_x$ of length $\lambda$ to $x$, with the other endpoint denoted by $x'$, and let $G$ be the resulting graph. For every nonnegative integer $q_0$, there exists a set $S\subseteq V(G)$ with $|S|\leq r$ and $|M_G(S)|\geq r\lambda+q_0$ if and only if there exists a set $Y\subseteq X$ with $|Y|=r$ and $|M_{G_0}(Y)|\geq q_0$.
\end{lemma}

\begin{proof}
Suppose that $Y\subseteq X$ satisfies $|Y|=r$ and $|M_{G_0}(Y)|\geq q_0$, and select $S=\{x':x\in Y\}$. For distinct $x,y\in Y$, the shortest $x'$--$y'$ paths in $G$ are precisely the extensions of shortest $x$--$y$ paths in $G_0$ by the pendant paths $Q_x$ and $Q_y$. As $r\geq 2$, every edge in a pendant path corresponding to a vertex of $Y$ is monitored by $S$. Moreover, for edges of $G_0$, monitoring by $S$ is equivalent to monitoring by $Y$; no other pendant path contains a monitored edge. Hence $|M_G(S)|=r\lambda+|M_{G_0}(Y)|\geq r\lambda+q_0$.

Conversely, suppose that $|S|\leq r$ and $|M_G(S)|\geq r\lambda+q_0$. Call $Q_x$ occupied if $S$ contains a vertex of $Q_x$ other than $x$. An unoccupied pendant path contains no monitored edge, since a shortest path between two vertices outside its interior cannot enter and leave through the same attachment vertex. If at most $r-1$ pendant paths are occupied, then
\[
|M_G(S)|\leq (r-1)\lambda+|E(G_0)|=r\lambda-1,
\]
contradicting the target. Therefore, exactly $r$ pendant paths are occupied, with precisely one selected vertex on each and no selected vertex in $G_0$. Let $Y\subseteq X$ be their attachment vertices. By the same shortest-path correspondence as in the forward direction, $M_G(S)\cap E(G_0)=M_{G_0}(Y)$, irrespective of the positions of the selected vertices along their pendant paths. Since the occupied pendant paths contain at most $r\lambda$ monitored edges, we obtain $r\lambda+q_0\leq |M_G(S)|\leq r\lambda+|M_{G_0}(Y)|$. Thus $|Y|=r$ and $|M_{G_0}(Y)|\geq q_0$, as required.
\end{proof}

We now adapt the pairwise compatibility mechanism of Theorem~\ref{thm:meg-split} to graphs of maximum degree three. The candidate vertices are represented by roots of binary trees, and the connections between pairs of roots distinguish adjacent and nonadjacent vertices of the source graph by the existence of one or two alternative shortest paths. Unlike in the split-graph construction, shortest paths between different pairs of candidates may share edges inside these trees. We therefore ensure that each compatible pair contributes a sufficiently large set of private monitored edges to outweigh the total possible contribution of shared edges. Lemma~\ref{lem:meg-force} then converts the resulting restricted-candidate instance into an ordinary unit-cost, unit-profit instance.

\begin{theorem}
\label{thm:meg-subcubic}
\textsc{Budgeted Maximum Monitoring Edge-Geodetic Set} is NP-complete and W[1]-hard parameterized by the budget $b$, even when the input graph has maximum degree at most three and all vertex costs and edge profits are one.
\end{theorem}

\begin{proof}
Let $(H,k)$ be an instance of \textsc{Clique}, with $s=|V(H)|\geq 3$ and $2\leq k\leq s$. For each $v\in V(H)$, construct a complete binary tree $T_v$ of height $h=\lceil\log_2(s-1)\rceil$, rooted at a vertex $x_v$. For every $u\in V(H)\setminus\{v\}$, designate a distinct leaf $a_{vu}$ of $T_v$; such a designation is possible because $T_v$ has at least $s-1$ leaves. Let $X=\{x_v:v\in V(H)\}$, and define
\[
\beta=\sum_{v\in V(H)}|E(T_v)|+2\binom{s}{2},
\qquad \ell=\beta+5.
\]
For each unordered pair $\{u,v\}\in\binom{V(H)}{2}$, introduce a connection between the leaves $a_{uv}$ and $a_{vu}$. If $uv\in E(H)$, the connection is a single path of length $\ell$. Otherwise, introduce vertices $z$ and $w$, edges $a_{uv}z$ and $wa_{vu}$, and two internally vertex-disjoint $z$--$w$ paths of length $\ell-2$ each. All connections have mutually disjoint interiors and are internally disjoint from the binary trees. Let $G_0$ denote the resulting graph. Notice that traversing any connection from one tree to another along a shortest route requires exactly $\ell$ edges, regardless of whether the corresponding vertices are adjacent in $H$.

For distinct roots $x_u,x_v\in X$, there is a path of length $2h+\ell$ following their designated root-to-leaf paths and the connection corresponding to $\{u,v\}$. Any path between these roots traversing at least two connections has length at least $2\ell>2h+\ell$, since $\ell>2h$. Every shortest path between the roots therefore uses their direct connection and the two unique root-to-leaf paths. When $uv\in E(H)$, this shortest path is unique, so the pair monitors all $\ell$ edges of its connection. When $uv\notin E(H)$, the two alternative $z$--$w$ paths ensure that neither contributes a monitored edge, while the two end edges $a_{uv}z$ and $wa_{vu}$ are monitored. In both cases, edges belonging to the binary trees may also be monitored. Crucially, no other pair of roots can monitor any edge of the connection corresponding to $\{u,v\}$, because its shortest paths use a different connection.

Let $U\subseteq V(H)$ have size $k$, and let $Y=\{x_v:v\in U\}$. All connections corresponding to edges of $H[U]$ contribute exactly $\ell|E(H[U])|$ distinct monitored edges. The remaining monitored edges lie in the binary trees or are end edges of connections corresponding to nonadjacent pairs; by definition, there are at most $\beta$ such edges in total. Consequently,
\[
\ell|E(H[U])|\leq |M_{G_0}(Y)|
\leq \ell|E(H[U])|+\beta.
\]
Set $q_0=\ell\binom{k}{2}$. If $U$ is a clique, the lower bound gives $|M_{G_0}(Y)|\geq q_0$. If $U$ is not a clique, the upper bound gives $|M_{G_0}(Y)|\leq \ell(\binom{k}{2}-1)+\beta<q_0$, since $\ell>\beta$. It follows that $H$ contains a clique of size $k$ if and only if some set of exactly $k$ roots monitors at least $q_0$ edges of $G_0$.

We now apply Lemma~\ref{lem:meg-force} to $(G_0,X)$ with $r=k$. In particular, let $\lambda=|E(G_0)|+1$, attach a pendant path of length $\lambda$ to every root, and denote the resulting graph by $G$. Set $b=k$ and $q=k\lambda+\ell\binom{k}{2}$, assigning unit costs and unit profits. By Lemma~\ref{lem:meg-force} and the preceding equivalence, $G$ admits a feasible solution attaining $q$ precisely when $H$ has a clique of size $k$. The degree bound is preserved: each root has degree two before the pendant path is attached and degree three afterward; every nonroot internal tree vertex has degree at most three, each designated leaf has degree at most two, and the vertices $z,w$ have degree three. All remaining vertices have degree at most two. Thus $\Delta(G)\leq 3$. Each tree contains $O(s)$ vertices, so $\beta,\ell=O(s^2)$, and the $\binom{s}{2}$ connections contain $O(s^4)$ edges in total. Since the $s$ pendant paths add $O(s^5)$ edges, the complete construction has polynomial size. Finally, $b=k$ preserves the parameter, establishing the claimed NP-completeness and W[1]-hardness.
\end{proof}

The degree restriction in Theorem~\ref{thm:meg-subcubic} is tight. To see this, we use the known monitoring edge-geodetic numbers of cycles rather than deriving them again. This yields a dichotomy with respect to the maximum degree for the unit-cost, unit-profit problem.

\begin{corollary}
\label{cor:meg-degree}
For unit vertex costs and unit edge profits, \textsc{Budgeted Maximum Monitoring Edge-Geodetic Set} is polynomial-time solvable on graphs of maximum degree at most two and NP-complete on graphs of maximum degree at most three.
\end{corollary}

\begin{proof}
NP-completeness follows from Theorem~\ref{thm:meg-subcubic}. A connected graph of maximum degree at most two is a single vertex, a path, or a cycle. A graph with no edge, or an instance with $b<2$, has optimum zero. For a nontrivial path and $b\geq 2$, selecting its endpoints monitors every edge and is optimal. For a cycle $C_n$, Dev et al.~\cite[Theorem~3.4]{dev2025monitoring} established that $\mathrm{meg}(C_n)=3$ for $n=3$ or $n\geq 5$, and $\mathrm{meg}(C_4)=4$. Hence, if $b\geq \mathrm{meg}(C_n)$, every edge can be monitored; otherwise, $b\leq 3$, and enumerating the $O(n^3)$ sets of at most $b$ vertices yields an optimal solution in polynomial time. This proves the claim for connected graphs. If disconnected graphs are allowed, the optimum for every feasible budget can be computed separately for each component using the same procedure, and a standard budget-allocation dynamic program over the components yields an optimum for the entire graph. The budget may be capped at the number of vertices, so this extension also runs in polynomial time.
\end{proof}

\subsection{Feedback Vertex Number and Pathwidth}

Kellerhals and Koana~\cite[Theorem~7]{kellerhals_et_al:LIPIcs.IPEC.2020.20} established W[1]-hardness of \textsc{Geodetic Set} parameterized by the combined feedback vertex number, pathwidth, and solution size. Their reduction from \textsc{Grid Tiling} encodes the values represented by candidate vertices through path lengths and enforces consistency using connection gadgets; moreover, deleting a parameter-bounded set of gadget vertices leaves a disjoint union of paths and subdivided stars. We adapt these ideas to our problem, using \textsc{Multicolored Clique} as the source problem. The crucial difference is that \textsc{Geodetic Set} requires a vertex to belong to at least one shortest path, whereas monitoring an edge requires it to belong to every shortest path between a selected pair. Accordingly, we combine the label-dependent path lengths of Kellerhals and Koana with the pairwise compatibility mechanism used in Theorem~\ref{thm:meg-split}: consistent choices have a unique shortest path, while inconsistent choices admit two edge-disjoint shortest paths. Sharing the hubs between many candidates allows us to control the structural parameters, and Lemma~\ref{lem:meg-force} restricts the effective selection to the candidate vertices.

\begin{theorem}
\label{thm:meg-fvs}
\textsc{Budgeted Maximum Monitoring Edge-Geodetic Set} is W[1]-hard parameterized by $\mathrm{fvs}+\mathrm{pw}+b$, even when the input graph is $2$-degenerate and all vertex costs and edge profits are one.
\end{theorem}

\begin{proof}
Let $H$ be an instance of \textsc{Multicolored Clique}, with its vertex set partitioned into $k$ color classes $V_1,\ldots,V_k$. This problem is W[1]-complete parameterized by $k$~\cite{meg-cygan}. For every $i<j$, let $E_{ij}=\{uv\in E(H):u\in V_i,\ v\in V_j\}$. We may assume that $k\geq 2$, each $V_i$ is nonempty, and $E_{ij}\neq\emptyset$ for all $i<j$, since instances violating these assumptions can be decided directly and mapped to fixed yes- or no-instances. Let $s=\max_{i\in[k]}|V_i|$, and let $\varphi_i:V_i\to[s]$ be an injective labeling of the vertices in $V_i$. We introduce a vertex candidate $x_v$ for every $v\in V_i$ and an edge candidate $y_e$ for every $e\in E_{ij}$. Define the candidate sets
\[
A_i=\{x_v:v\in V_i\},\qquad
B_{ij}=\{y_e:e\in E_{ij}\},
\]
and let $\mathcal{C}=\{A_i:i\in[k]\}\cup\{B_{ij}:i<j\}$, $X=\bigcup_{C\in\mathcal{C}}C$, and $r=|\mathcal{C}|=k+\binom{k}{2}$. We intend to select one candidate from each set and enforce that every selected edge candidate represents an edge joining the vertices represented by the selected vertex candidates. Let $\ell=4s+4$. All paths introduced below have mutually disjoint interiors, disjoint from the candidate vertices and the hubs.

We first describe the connections encoding consistency. For every $i<j$ and $p\in\{i,j\}$, introduce three hubs $h_0,h_+,h_-$, shared by all candidates in $A_p\cup B_{ij}$ and distinct from the hubs for other pairs of candidate sets. For $x_v\in A_p$ and $y_e\in B_{ij}$, let $a=\varphi_p(v)$ and $c=\varphi_p(v_p(e))$, where $v_p(e)$ is the endpoint of $e$ belonging to $V_p$. Connect each candidate to the three hubs by paths of the lengths specified in the following table:
\[
\begin{array}{c|ccc}
&h_0&h_+&h_-\\ \hline
x_v&\ell&\ell+1+2a&\ell+1-2a\\
y_e&\ell&\ell+1-2c&\ell+1+2c
\end{array}
\]
Each entry in the $h_0$ column represents a single path, whereas each entry in the $h_+$ and $h_-$ columns represents two internally vertex-disjoint paths of the specified length. In particular, this construction is performed once per candidate for the given triple of hubs, rather than once per pair of candidates. For every other unordered pair of distinct candidate sets $C,D\in\mathcal{C}$, introduce a single hub and connect every candidate of $C\cup D$ to it by a path of length $\ell$. Finally, for each candidate set $C\in\mathcal{C}$, introduce a private hub $h_C$ and connect every candidate in $C$ to $h_C$ by two internally vertex-disjoint paths of length $\ell-1$. Let $G_0$ denote the resulting connected graph.

To characterize shortest paths between candidates, observe that every candidate-to-hub path has length at least $\ell+1-2s$. Any path between two distinct candidates traversing at least two hubs must use at least four such paths, and consequently has length at least
\[
4(\ell+1-2s)=8s+20>8s+8=2\ell.
\]
On the other hand, any pair of candidates from distinct sets has a path of length $2\ell$ through their common central hub, and any pair from the same set has a path of length $2\ell-2$ through its private hub. Since every path between distinct candidates contains a hub, it follows that every shortest path between them contains exactly one hub.

Consider first $x_v\in A_p$ and $y_e\in B_{ij}$, where $p\in\{i,j\}$. The preceding observation implies that their shortest paths pass through one of the three hubs introduced for these two sets. With $a=\varphi_p(v)$ and $c=\varphi_p(v_p(e))$, the corresponding path lengths are
\[
d_0=2\ell,\qquad d_+=2\ell+2+2(a-c),\qquad
d_-=2\ell+2-2(a-c).
\]
If $v=v_p(e)$, then $a=c$, and $d_0<d_+=d_-$; consequently, there is a unique shortest path through $h_0$, monitoring exactly $2\ell$ edges. If $v\neq v_p(e)$, injectivity of $\varphi_p$ implies $|a-c|\geq 1$, and thus $\min\{d_+,d_-\}=2\ell+2-2|a-c|\leq d_0$. At least one of $h_+,h_-$ therefore lies on a shortest path. As each candidate has two internally vertex-disjoint paths to that hub, the corresponding choices give two edge-disjoint shortest paths between $x_v$ and $y_e$, including when there is a tie with $d_0$. By the observation preceding~\eqref{eq:meg-pair-bound}, the pair monitors no edge. This establishes that a pair subject to a consistency condition monitors exactly $2\ell$ edges if its labels agree, and monitors no edge otherwise.

For candidates belonging to distinct sets not subject to a consistency condition, their sole common hub yields a unique shortest path of length $2\ell$, so the pair monitors exactly $2\ell$ edges. For two candidates belonging to the same set $C$, their private hub $h_C$ gives a path of length $2\ell-2$. A shortest path cannot pass through a hub connected to those candidates by single paths of length $\ell$, since such a route has length $2\ell$. Every remaining shared hub, including $h_C$, is connected to each candidate by two equal-length internally vertex-disjoint paths. Hence a shortest path through any such hub admits an edge-disjoint alternative, and the pair monitors no edge. Combining these observations, every pair of distinct candidates monitors at most $2\ell$ edges, with equality precisely when the candidates belong to distinct sets and satisfy the consistency condition between these sets whenever one is required. Furthermore, for a set containing at most one candidate from each candidate set, the positively contributing pairs monitor pairwise disjoint sets of edges: each uses the central hub of its corresponding pair of sets, and the paths associated with distinct hubs have disjoint edge sets.

We complete the instance by applying Lemma~\ref{lem:meg-force} to $(G_0,X)$ with $r=k+\binom{k}{2}$ and $q_0=2\ell\binom{r}{2}$. Specifically, let $\lambda=|E(G_0)|+1$ and attach a pendant path of length $\lambda$ to every candidate, obtaining $G$. Assign unit costs and profits and set
\[
b=r,\qquad q=r\lambda+2\ell\binom{r}{2}.
\]
By Lemma~\ref{lem:meg-force}, it is sufficient to show that $H$ contains a multicolored clique if and only if there exists $Y\subseteq X$ of size $r$ with $|M_{G_0}(Y)|\geq q_0$. If $\{v_1,\ldots,v_k\}$ is a multicolored clique, where $v_i\in V_i$, select $x_{v_i}$ from each $A_i$ and $y_{v_iv_j}$ from each $B_{ij}$. The resulting set contains one candidate from each set, and every consistency condition is satisfied. Therefore, every pair contributes exactly $2\ell$ distinct edges, with no overlap between pairs, so $|M_{G_0}(Y)|=2\ell\binom{r}{2}$. Conversely, if a set $Y\subseteq X$ of size $r$ attains at least this value, then~\eqref{eq:meg-pair-bound}, applied to $G_0$ with $L=2\ell$ and budget $r$, implies that each pair monitors exactly $2\ell$ edges. No two selected candidates can belong to the same set, and hence precisely one is selected from each of the $r$ sets. Writing $x_{v_i}$ for the candidate selected from $A_i$ and $y_{e_{ij}}$ for that selected from $B_{ij}$, pairwise consistency forces both endpoints of $e_{ij}$ to be $v_i$ and $v_j$, respectively. Thus $e_{ij}=v_iv_j\in E(H)$ for every $i<j$, and the selected vertices form a multicolored clique. This proves the correctness of the reduction.

It remains to bound the structural parameters. Let $Z$ be the set of all hubs; there is one central hub for each unordered pair of distinct candidate sets, two additional hubs for each of the $2\binom{k}{2}$ consistency conditions, and one private hub for each candidate set. Hence
\[
|Z|=\binom{r}{2}+4\binom{k}{2}+r=O(k^4).
\]
As in the structural argument of Kellerhals and Koana~\cite[Observation~1]{kellerhals_et_al:LIPIcs.IPEC.2020.20}, deleting the hub vertices leaves a disjoint union of subdivided stars. Indeed, each component of $G-Z$ consists of a candidate vertex together with the remaining portions of its incident candidate-to-hub paths and its attached pendant path. It follows that $G-Z$ is a forest of pathwidth at most two. To obtain a path decomposition of $G$, process these components consecutively, retaining the center of each subdivided star while processing its arms, and add all vertices of $Z$ to every bag. Consequently,
\[
\operatorname{fvs}(G)\leq |Z|=O(k^4),\qquad
\operatorname{pw}(G)\leq |Z|+2=O(k^4).
\]
Moreover, every vertex outside $X\cup Z$ has degree at most two, and $X\cup Z$ is an independent set because every candidate-to-hub path has length at least two. Any nonempty subgraph therefore either contains a vertex outside $X\cup Z$ of degree at most two, or is edgeless, proving that $G$ is $2$-degenerate. Finally, each candidate is connected to $O(r)$ hubs by a constant number of paths of length $O(s)$, giving $|E(G_0)|=O(|X|rs)$. The pendant paths add $O(|X|(|E(G_0)|+1))$ edges, so the construction has polynomial size. Together with $b=r=O(k^2)$, these bounds imply $\operatorname{fvs}(G)+\operatorname{pw}(G)+b=O(k^4)$, which completes the parameterized reduction.
\end{proof}

The proof of Theorem~\ref{thm:meg-fvs} establishes a slightly stronger structural property than bounded feedback vertex number: deleting a parameter-bounded set of vertices leaves a disjoint union of subdivided stars. Since treewidth is at most pathwidth, we obtain the following consequences directly from the same reduction.

\begin{corollary}
\label{cor:meg-tw}
For unit vertex costs and unit edge profits, \textsc{Budgeted Maximum Monitoring Edge-Geodetic Set} is W[1]-hard parameterized by $\mathrm{tw}+b$, and hence also by $\mathrm{tw}$ alone. Furthermore, the problem remains W[1]-hard parameterized by the budget and the minimum number of vertices whose deletion results in a disjoint union of subdivided stars.
\end{corollary}

\begin{proof}
The first claim follows from Theorem~\ref{thm:meg-fvs} and $\operatorname{tw}(G)\leq\operatorname{pw}(G)$. For the second claim, the set $Z$ in the proof of Theorem~\ref{thm:meg-fvs} has size $O(k^4)$, and every component of $G-Z$ is a subdivided star. Since the budget is $O(k^2)$, the combined parameter is again bounded by a function of the source parameter $k$. Both statements therefore follow from the same parameterized reduction.
\end{proof}

The preceding results show that neither treewidth alone nor chordality alone suffices for fixed-parameter tractability, even for unit vertex costs and unit edge profits. The latter follows from Corollary~\ref{cor:meg-chordal}, since chordal graphs have no induced cycle of length greater than three. In the following section, we show that the combination of these structural parameters permits efficient algorithms even for arbitrary vertex costs and edge profits.
\section{Algorithms for the Budgeted Maximum Monitoring
Edge-Geodetic Set}
\label{sec:weighted}

We now consider the problem with arbitrary positive integer vertex costs and nonnegative integer edge profits, retaining unit lengths for all edges of $G$. Recall that the problem is para-NP-hard parameterized by treewidth, since it is NP-hard even on stars, and that Theorem~\ref{thm:meg-fvs} establishes W[1]-hardness parameterized by treewidth even for unit costs and unit profits. We develop a dynamic programming framework for tree decompositions in which the distances between vertices of each intersection of adjacent bags are bounded. Using known results on minimal triangulations, we obtain such a decomposition when both treewidth and chordality are bounded. We then remove the restriction on chordality for graphs of treewidth at most two by introducing a more compact description of selected vertices. Finally, we adapt the exact algorithms into approximation schemes using profit scaling.

\subsection{A Dynamic Programming Framework}

The main obstacle to dynamic programming over a tree decomposition is that two selected vertices on one side of a separator may monitor an edge on the other side. Foucaud et al.~\cite{meg-foucaud} developed a dynamic program for the classical MEG-set problem on chordal graphs, exploiting the fact that bags can be chosen to be cliques. To extend this approach to budgeted monitoring on more general graphs, we require a description of the selected vertices on either side of a separator that remains sufficient even when distances within a bag are not all one. Let $H$ and $K$ be edge-disjoint subgraphs with $H\cup K=G$ and $V(H)\cap V(K)=A$; we call $A$ their \emph{boundary}. The subgraphs need not be connected. For a set $S$ of selected vertices, write $S_H=S\cap(V(H)\setminus A)$ and $S_K=S\cap(V(K)\setminus A)$, treating selected vertices of $A$ separately. Distances in disconnected subgraphs are interpreted as infinity. We first illustrate the information needed to handle pairs on the same side of a boundary of size two.

\begin{lemma}
\label{lem:meg-two}
Let $A=\{u,v\}$ and $e\in E(K)$. There exist two vertices of $S_H$ monitoring $e$ if and only if $e\in M_G(u,v)$ and there exist distinct $x,y\in S_H$ satisfying $d_H(x,y)>d_G(x,y)$.
\end{lemma}

\begin{proof}
Suppose that $x,y\in S_H$ monitor $e$. Since $e\in E(K)$, no shortest $x$--$y$ path lies entirely in $H$, so $d_H(x,y)>d_G(x,y)$. Any shortest $x$--$y$ path using an edge of $K$ enters and leaves $K$ at the distinct boundary vertices $u,v$. Its portion between them is a shortest $u$--$v$ path in $G$, and the portions before and after it lie in $H$. If $e\notin M_G(u,v)$, replacing the middle portion by a shortest $u$--$v$ path avoiding $e$ yields an $x$--$y$ walk of length $d_G(x,y)$ avoiding $e$, hence a shortest path avoiding $e$, a contradiction. Conversely, if $d_H(x,y)>d_G(x,y)$, every shortest $x$--$y$ path traverses $K$ and contains a shortest $u$--$v$ subpath. As $e\in M_G(u,v)$, each such path contains $e$, so $x,y$ monitor $e$.
\end{proof}

Lemma~\ref{lem:meg-two} motivates storing not only information about individual selected vertices but also information about pairs belonging to the same side. Let $(T,\mathcal{X})$ be a tree decomposition, and assign each edge of $G$ to exactly one bag containing its endpoints. For $ij\in E(T)$, define $H_{i\to j}$ to have the vertices appearing in bags of the component of $T-ij$ containing $i$, and the edges assigned to those bags. The opposite side is $H_{j\to i}$. By the connectedness condition of the decomposition, the sides intersect precisely in $A_{ij}=X_i\cap X_j$ and are edge-disjoint. Since $G$ is connected, we may discard redundant branches with empty intersections and assume every boundary is nonempty. An \emph{incident side} of a bag $X_i$ refers to $H_{j\to i}$ for a neighbor $j$ of $i$. We next formulate a description that can be combined at a bag without knowing the identities of selected vertices internal to its incident sides.

\begin{lemma}
\label{lem:meg-summary}
Let $H$ be a side of a boundary $A$ in a tree decomposition of $G$, where $|A|\leq a$ and $d_G(u,v)\leq\lambda$ for all $u,v\in A$. The information about selected vertices in $V(H)\setminus A$ can be represented by a description with at most
\[
f_0(a,\lambda)=2^{(\lambda+2)^a}\cdot 2^{2^{\binom{a}{2}}}
\]
possible values. The descriptions of all incident sides of a bag, together with its selected vertices, suffice to determine the edges assigned to that bag that are monitored, and to compute the description of the side obtained by combining that bag with all but one of its incident sides.
\end{lemma}

\begin{proof}
For each $x\in S_H$, define $\rho_x=\min_{u\in A}d_G(x,u)$ and the normalized distance profile $P_x$ by
\[
P_x(u)=\begin{cases}
d_H(x,u)-\rho_x,&\text{if }d_H(x,u)=d_G(x,u),\\
\infty,&\text{otherwise}.
\end{cases}
\]
A shortest path from $x$ to a nearest boundary vertex reaches that vertex entirely within $H$, so at least one coordinate is zero. By the triangle inequality and the bound on distances within $A$, every finite coordinate is an integer in $\{0,\ldots,\lambda\}$. Consequently, there are at most $(\lambda+2)^a$ possible profiles. We retain the set $\mathcal{P}_H=\{P_x:x\in S_H\}$ of realized profiles, without multiplicities, and hence at most $2^{(\lambda+2)^a}$ possibilities suffice for the individual-vertex information. Discarding a coordinate for which the internal distance exceeds the global distance is legitimate because a globally shortest path cannot contain a nonshortest subpath.

As suggested by Lemma~\ref{lem:meg-two}, individual profiles alone do not describe pairs of selected vertices belonging to the same side. For every $R\subseteq\binom{A}{2}$, let $H_R$ be obtained from $H$ by adding an auxiliary edge of length $d_G(u,v)$ for each $\{u,v\}\in R$, retaining parallel edges separately when necessary. These auxiliary edges represent shortest paths and carry no profit. In particular, $d_{H_R}(x,y)\geq d_G(x,y)$ for all $x,y\in V(H)$. Define
\[
B_H(R)=\begin{cases}
1,&\text{if some distinct }x,y\in S_H\text{ satisfy }d_{H_R}(x,y)>d_G(x,y),\\
0,&\text{otherwise}.
\end{cases}
\]
The description of $H$ consists of $\mathcal{P}_H$ and the bit $B_H(R)$ for every such $R$. There are at most $2^{\binom{a}{2}}$ bits, so the total number of descriptions is at most $f_0(a,\lambda)$ as stated.

\paragraph{Interpreting the pair information.}
Let $D$ represent any collection of connections outside $H$ whose vertex set intersects $H$ only in $A$. We allow positively weighted auxiliary edges, each representing a walk in $G$ of the same length. Define $R_D=\{\{u,v\}\in\binom{A}{2}:d_D(u,v)=d_G(u,v)\}$. For distinct $x,y\in S_H$, we claim that
\begin{equation}
\label{eq:meg-pair-replacement}
d_{H\cup D}(x,y)=d_G(x,y)\quad\Longleftrightarrow\quad d_{H_{R_D}}(x,y)=d_G(x,y).
\end{equation}
Every maximal portion in $D$ of a path of length $d_G(x,y)$ between $x,y$ has boundary endpoints $u,v$ and length $d_G(u,v)$: otherwise its replacement by a shorter path in $G$ would contradict the global distance. Thus it may be replaced by the corresponding auxiliary edge in $H_{R_D}$. Conversely, every additional edge in a shortest path of length $d_G(x,y)$ in $H_{R_D}$ can be expanded into a path of the same length in $D$. Both transformations preserve the length, and every edge involved represents a walk in $G$, so neither graph can contain an $x$--$y$ walk shorter than $d_G(x,y)$. This proves~\eqref{eq:meg-pair-replacement}. In particular, $B_H(R_D)=1$ if and only if some selected pair internal to $H$ loses all globally shortest paths in $H\cup D$. Taking $D=K-e$ when $G=H\cup K$ recovers the test for a pair in $S_H$ monitoring $e\in E(K)$, generalizing the reasoning of Lemma~\ref{lem:meg-two}.

\paragraph{Combining descriptions at a bag.}
Consider a bag $X_i$ with incident sides $H_1,\ldots,H_r$ and boundaries $A_1,\ldots,A_r$. The graph on $X_i$ consisting of all edges assigned to $X_i$ (of length one) and an auxiliary edge of length $d_{H_j}(u,v)$ for each $j$ and each pair $u,v\in A_j$ with finite distance preserves distances between vertices of $X_i$. Parallel edges from different sides are retained separately. This follows by replacing portions of paths lying within a side by its corresponding distance edges, and conversely expanding those edges into paths. The same reasoning applies when some sides or assigned edges are omitted, or additional edges of lengths equal to global distances are introduced. For a graph $D$ formed in this way, let $\delta_D$ denote its distance function restricted to $X_i$, computed from the auxiliary graph. Partition the selected vertices under consideration into the selected internal vertices of each included side and one singleton part for each selected bag vertex $z$, with boundary $\{z\}$, profile zero, and offset $\rho_z=0$. We distinguish pairs of vertices in different parts from pairs in the same part.

For profiles $P$ and $Q$ with boundaries $A_j$ and $A_h$, define
\[
\mu(P,Q;\delta)=\min_{u\in A_j,\ v\in A_h}\{P(u)+\delta(u,v)+Q(v)\}.
\]
For selected vertices $x,y$ in different parts, considering the first vertex $u$ of $A_j$ and the last vertex $v$ of $A_h$ on a shortest $x$--$y$ path yields
\[
d_G(x,y)=\rho_x+\rho_y+\mu(P_x,P_y;d_G).
\]
The initial and terminal portions lie in their corresponding parts and have globally shortest lengths, so their profile coordinates are finite, and $u$ is encountered no later than $v$. Conversely, concatenating the corresponding internal paths and a globally shortest $u$--$v$ path realizes each finite candidate expression as the length of a walk in $G$. The same argument for the existence of a globally shortest path in $D$ yields
\begin{equation}
\label{eq:meg-cross-test}
d_D(x,y)>d_G(x,y)\quad\Longleftrightarrow\quad
\mu(P_x,P_y;\delta_D)>\mu(P_x,P_y;d_G).
\end{equation}
Coordinates discarded from a profile cannot occur on a globally shortest path, and the internal parts containing $x$ and $y$ remain intact in $D$. The middle portion may visit these parts again; retaining their distance edges when computing $\delta_D$ is therefore essential. The offsets cancel in the comparison, and because the parts are disjoint, a representative of each realized profile suffices to test for a witnessing pair.

For pairs in the same part $H_j$, remove from the auxiliary graph only the edges representing $H_j$, leaving its boundary vertices and all other connections. The resulting distance function on $A_j$ is that of the outside graph $D'$ in the decomposition $D=H_j\cup D'$. Compute $R_{D'}$ as above and check $B_{H_j}(R_{D'})$, which by~\eqref{eq:meg-pair-replacement} tests whether some selected pair in that part loses all globally shortest paths. These two tests exhaust all possibilities for distinct selected vertices. Thus, to determine whether an edge $e$ assigned to $X_i$ is monitored, include all its incident sides and all assigned edges except $e$, and apply the tests to $D=G-e$. A positive answer is equivalent to the existence of two selected vertices whose distance increases upon deleting $e$, proving the first assertion.

\paragraph{Computing the outgoing description.}
Let $H$ be the combination of $X_i$, all its assigned edges, and every incident side except the one with boundary $A$. The selected vertices internal to $H$ consist precisely of selected vertices internal to the included sides and selected bag vertices in $X_i\setminus A$. Let $P$ be an incoming realized profile on $A_j$, or the zero profile of one of these selected singleton bag vertices. For $v\in A$, define
\[
g(v)=\min_{u\in A_j}\{P(u)+d_G(u,v)\},\qquad
h(v)=\min_{u\in A_j}\{P(u)+\delta_H(u,v)\}.
\]
For any vertex $x$ realizing $P$, the first-boundary argument used above gives $d_G(x,v)=\rho_x+g(v)$, and a globally shortest $x$--$v$ path exists within $H$ precisely when $h(v)=g(v)$. The normalized profile of $x$ on the new boundary is therefore
\[
P'(v)=\begin{cases}
g(v)-\min_{w\in A}g(w),&\text{if }h(v)=g(v),\\
\infty,&\text{otherwise}.
\end{cases}
\]
Applying this transformation to every realized incoming profile and every selected singleton outside $A$ gives exactly $\mathcal{P}_H$. For each $R\subseteq\binom{A}{2}$, augment the auxiliary graph of $H$ by the corresponding distance edges and perform the two pair tests described above, considering only the selected vertices internal to $H$. Their answer determines $B_H(R)$ by its definition. This computes the entire outgoing description and proves the second assertion.
\end{proof}

The main consequence of Lemma~\ref{lem:meg-summary} is that a dynamic program can determine the monitored edges assigned to a bag even if their witnessing vertices lie entirely outside the subtree rooted at that bag. Accordingly, our states retain the descriptions of both sides of a boundary: the description of the selected vertices outside the processed subtree is supplied as a condition, and its compatibility with all other descriptions is enforced by the transitions. This avoids counting an edge before the information needed to determine its monitoring status is available.

\begin{theorem}
\label{thm:meg-local}
Let $(T,\mathcal{X})$ be a tree decomposition of $G$ of width $\mathrm{tw}$ with $O(n)$ bags. Suppose that for each $ij\in E(T)$ and all $u,v\in X_i\cap X_j$ we have $d_G(u,v)\leq\lambda$. Then \textsc{Budgeted Maximum Monitoring Edge-Geodetic Set} can be solved exactly in $f(\mathrm{tw},\lambda)(b+1)^2|I|^{O(1)}$ time, for some computable function $f$.
\end{theorem}

\begin{proof}
We first bound the degree of the decomposition without introducing new boundaries violating the distance restriction. Root $T$ arbitrarily. At each original bag $X_i$, partition its original children according to their intersection $A$ with $X_i$. There are at most $2^{\mathrm{tw}+1}$ groups. For a group containing more than one child, replace their connections to $X_i$ by a rooted binary tree of copies of $A$, attaching its root to $X_i$ and the original children to distinct leaves. Every new intersection is equal to the original intersection $A$, so the width, the distance restriction, and the connectedness of the bags containing any vertex are preserved. The total number of new bags is linear in the number of original tree edges, and the degree of each node is at most $\max\{3,2^{\mathrm{tw}+1}+1\}$. We henceforth use this modified decomposition with $O(n)$ bags. Assign each graph edge to one bag containing both endpoints, and charge the cost of each selected vertex at the highest bag containing it; the latter is unique by the connectedness condition. Precompute the global distance matrix and the distances between boundary vertices within each directed side, all of which can be obtained in polynomial time.

\paragraph{States and transitions.}
For a nonroot node $i$ with parent $j$ and boundary $A=X_i\cap X_j$, we use a table $D_i[Z,\sigma,\tau,s]$, where $Z\subseteq A$ is the set of selected boundary vertices, $\sigma$ describes the selected internal vertices of the outside side $H_{j\to i}$, $\tau$ describes the selected internal vertices of the subtree side $H_{i\to j}$, and $s\in\{0,\ldots,b\}$ is the total cost charged within the subtree. The table maximizes the total profit of monitored edges assigned to bags of the subtree over locally compatible choices with these indices, using $-\infty$ for infeasible entries. The outside description $\sigma$ is a formal condition; we do not independently impose its realizability. Rather, we enforce the consistency of all directed descriptions, and prove below that every accepted computation at the root realizes them simultaneously.

Consider node $i$ with children $h_1,\ldots,h_r$. Enumerate a selected set $U\subseteq X_i$ with $U\cap A=Z$ and one incoming description $\tau_h$ for each child. Together with $\sigma$, these provide the descriptions of all incident sides. By Lemma~\ref{lem:meg-summary}, compute the total profit $w_i$ of monitored edges assigned to $X_i$ and the outgoing description to every neighbor. Require that the outgoing description to the parent equals $\tau$, and let $\sigma_h$ be the computed outgoing description to child $h$. The selected set on its boundary is $Z_h=U\cap X_h$. The cost charged at $X_i$ is $s_i=c(U\setminus A)$, since precisely those selected vertices appear for the first time at $i$. For each fixed combination of structural choices, the attainable value at cost $s$ is
\[
w_i+\max_{\substack{\sum_{h}s_h=s-s_i\\0\leq s_h\leq b}}
\sum_{h\in\{h_1,\ldots,h_r\}}D_h[Z_h,\sigma_h,\tau_h,s_h].
\]
Taking the maximum over the compatible structural choices gives the desired entry. At a leaf, the sum of child costs and profits is zero, and we require $s=s_i$. At the root, the outside description and the outgoing condition to a parent are omitted, the local cost is $c(U)$, and we maximize over total costs at most $b$.

\paragraph{Correctness.}
Every feasible set $S$ induces selected bag sets $U_i=S\cap X_i$ and actual descriptions for every directed side. These choices satisfy all transition conditions by the second assertion of Lemma~\ref{lem:meg-summary}; the first assertion ensures that each $w_i$ equals the profit of the edges assigned to $X_i$ monitored by $S$. Each vertex cost and monitored edge profit is counted exactly once, so the root accepts these choices with total cost $c(S)$ and profit $p(M_G(S))$. Conversely, consider a complete collection of choices accepted at the root. The selected sets in adjacent bags agree on their intersection, and hence define a unique global set $S$ by the connectedness condition. We show that the directed-side descriptions in the accepted computation are exactly those induced by $S$, including the outside descriptions that were initially treated as formal conditions. Induct on the number of bags in a directed side $H_{i\to j}$. For a side consisting of one bag, its description is determined directly by the selected vertices of that bag outside the boundary and the edges assigned to it. In general, the transition computes the description towards $j$ from the selected vertices of $X_i$ and the incoming descriptions from every neighbor other than $j$. Each corresponds to a directed side strictly smaller than $H_{i\to j}$, so all are correct by induction. The combining property in Lemma~\ref{lem:meg-summary} implies that the outgoing description is also correct. The induction applies to both directions of every tree edge, ruling out fictitious conditional descriptions in a complete accepted computation. Consequently every computed local profit is correct, and the total profit and cost are precisely those of $S$. The root budget constraint gives $c(S)\leq b$, proving optimality. An optimal set can be recovered by storing the maximizing choices.

\paragraph{Running time.}
Each boundary has size at most $\mathrm{tw}+1$, so Lemma~\ref{lem:meg-summary} bounds the possible descriptions per direction by $f_0(\mathrm{tw}+1,\lambda)$. There are at most $2^{\mathrm{tw}+1}$ choices of selected vertices per bag and a parameter-bounded number of incident sides. Hence the number of combinations of incoming descriptions and bag selections is bounded by a function of $\mathrm{tw}$ and $\lambda$; outgoing descriptions are computed, not guessed independently. For a fixed combination, the local tests and distance computations use auxiliary graphs on at most $\mathrm{tw}+1$ vertices. The recurrence for all budget entries is evaluated by successively convolving the child tables in the max-plus semiring, taking $O((b+1)^2)$ arithmetic operations per child. All stored numerical quantities have polynomial binary encoding length. As there are $O(n)$ bags, the claimed running time follows for a computable function $f$.
\end{proof}

Theorem~\ref{thm:meg-local} shows that it is sufficient to bound the distances within boundaries, rather than the diameter of the entire graph. The latter implies the former for any tree decomposition, but is unnecessarily restrictive for graphs admitting decompositions with small-diameter bags. We next exploit the relationship between chordality and tree-length to obtain an exact algorithm for their combination with treewidth.

\subsection{Treewidth and Chordality}

The tree-length of a graph is the smallest possible maximum diameter of a bag, measured in the original graph metric, over its tree decompositions. Gavoille et al.~\cite{gavoille2001approximate} and Dourisboure and Gavoille~\cite{dourisboure2007tree} established the relationship between bounded chordality and bounded tree-length. More specifically, the diameter of a minimal separator of an $\ell$-chordal graph is at most $\lfloor\ell/2\rfloor$~\cite[Lemma~10]{dourisboure2007tree}. A bound on tree-length alone does not ensure a bound on the width of the same decomposition. We use the known separator-diameter result together with a minimal triangulation contained in a width-optimal triangulation to achieve both properties simultaneously.

\begin{lemma}
\label{lem:meg-chord-bags}
Every graph $G$ admits a tree decomposition of width $\mathrm{tw}$ with $O(n)$ bags such that, for every bag $X_i$ and all $u,v\in X_i$,
\[
d_G(u,v)\leq\max\{1,\lfloor\ell/2\rfloor\}.
\]
Moreover, such a decomposition can be computed in $f(\mathrm{tw})n^{O(1)}$ time, for some computable function $f$.
\end{lemma}

\begin{proof}
Using the fixed-parameter algorithm for treewidth~\cite{meg-bodlaender}, compute a width-optimal tree decomposition of $G$ and complete each bag into a clique, obtaining a chordal supergraph $H$ of $G$. Indeed, $H$ is the intersection graph of the subtrees representing vertices in the decomposition, and the Helly property of subtrees implies that every clique of $H$ is contained in an original bag. Thus $\omega(H)\leq\mathrm{tw}+1$. A triangulation can be reduced in polynomial time to a minimal triangulation contained in it~\cite{meg-heggernes}. Let $J$ be such a minimal triangulation of $G$ contained in $H$, so $\omega(J)\leq\mathrm{tw}+1$. The maximal cliques of $J$ form the bags of a clique tree, which is also a tree decomposition of $G$ of width at most $\mathrm{tw}$, and therefore exactly $\mathrm{tw}$ by optimality of the original width.

For two distinct vertices $u,v$ in a bag of this clique tree, $uv\in E(J)$. If $uv\in E(G)$, then $d_G(u,v)=1$. Otherwise, the characterization of minimal triangulations by completion of minimal separators~\cite{meg-parra,meg-heggernes} implies that $u,v$ belong to a common minimal separator of $G$. Applying the known bound on the diameter of minimal separators~\cite[Lemma~10]{dourisboure2007tree}, we get $d_G(u,v)\leq\lfloor\ell/2\rfloor$. Thus every bag has diameter at most $\max\{1,\lfloor\ell/2\rfloor\}$ in $G$. The number of maximal cliques of a chordal graph is at most $n$, and both the reduction to a minimal triangulation and the construction of its clique tree are polynomial-time procedures. The required running time follows.
\end{proof}

Combining Lemma~\ref{lem:meg-chord-bags} with the dynamic programming framework yields the following result, which applies even when the overall diameter is unbounded. For example, paths have bounded treewidth and chordality but can have arbitrarily large diameter.

\begin{theorem}
\label{thm:meg-chord}
\textsc{Budgeted Maximum Monitoring Edge-Geodetic Set} admits an exact pseudo-FPT algorithm parameterized by $\mathrm{tw}+\ell$. More precisely, it can be solved in $f(\mathrm{tw},\ell)(b+1)^2|I|^{O(1)}$ time, for some computable function $f$.
\end{theorem}

\begin{proof}
By Lemma~\ref{lem:meg-chord-bags}, compute a width-$\mathrm{tw}$ decomposition with $O(n)$ bags whose diameters in $G$ are bounded by $\lambda=\max\{1,\lfloor\ell/2\rfloor\}$. Its boundaries satisfy the same bound, so Theorem~\ref{thm:meg-local} gives an exact algorithm running in $f(\mathrm{tw},\lambda)(b+1)^2|I|^{O(1)}$ time. Since $\lambda$ is bounded by a function of $\ell$, this gives the stated dependence. The algorithm need not compute the chordality: after constructing the decomposition, the actual maximum distance within its boundaries can be determined directly from the global distance matrix.
\end{proof}

Theorem~\ref{thm:meg-chord} contrasts with the W[1]-hardness for treewidth alone established in Theorem~\ref{thm:meg-fvs} and the NP-hardness for chordality at most three established in Corollary~\ref{cor:meg-chordal}. Their combination yields a pseudo-FPT algorithm for arbitrary costs and profits, and an FPT algorithm when all vertex costs are one, since in that case the budget may be capped at $n$. As chordal graphs have chordality at most three, we obtain the following consequence.

\begin{corollary}
\label{cor:meg-chord-positive}
On chordal graphs, \textsc{Budgeted Maximum Monitoring Edge-Geodetic Set} admits an exact pseudo-FPT algorithm parameterized by treewidth. Moreover, when all vertex costs are one, the problem is FPT parameterized by treewidth even for arbitrary nonnegative edge profits.
\end{corollary}

\begin{proof}
Substitute $\ell\leq 3$ in Theorem~\ref{thm:meg-chord} to obtain running time $f(\mathrm{tw})(b+1)^2|I|^{O(1)}$. If all vertex costs are one, replace $b$ by $\min\{b,n\}$, giving running time $f(\mathrm{tw})|I|^{O(1)}$.
\end{proof}

For classical MEG-set on chordal graphs, Foucaud et al.~\cite{meg-foucaud} gave an FPT algorithm with respect to treewidth. Marcille and Oijid~\cite{marcille2026algorithm} subsequently obtained a polynomial-time algorithm for all chordal graphs. Our corollary concerns the distinct budgeted maximization problem, for which NP-hardness already holds on split graphs. It extends tractability to a setting with a budget constraint, partial monitoring, and arbitrary nonnegative edge profits, under the stated structural and numerical restrictions.

\subsection{Graphs of Treewidth at Most Two}

Even in graphs of treewidth two, the distance between boundary vertices can be arbitrarily large (for instance, in long cycles). Hence the number of profiles in Lemma~\ref{lem:meg-summary} cannot be bounded solely by the treewidth. However, for a boundary of size two, the information required for testing pairs in different parts can be compressed into two extremal distance differences, without depending on chordality. Let $H$ be a side with ordered boundary $A=\{u,v\}$. For $x\in S_H$, define $\xi_H(x)=d_H(x,u)-d_H(x,v)$. Every selected internal vertex reaches at least one boundary vertex within $H$, since $G$ is connected. We interpret $\xi_H(x)=-\infty$ when only $u$ is reachable and $\xi_H(x)=+\infty$ when only $v$ is reachable. For nonempty $S_H$, define
\[
l_H=\min_{x\in S_H}\xi_H(x),\qquad r_H=\max_{x\in S_H}\xi_H(x).
\]
We retain an additional emptiness bit, and, as in Lemma~\ref{lem:meg-summary}, the bits $B_H(R)$ to handle pairs in the same part. For a singleton boundary, only the existence of a selected internal vertex is needed to describe individual selected vertices.

\begin{lemma}
\label{lem:meg-extrema}
Suppose that every boundary under consideration has size at most two. In the computations of Lemma~\ref{lem:meg-summary} involving pairs of selected vertices belonging to different parts, it suffices to retain $l_H$ and $r_H$ for every nonempty selected set internal to a side $H$ with boundary of size two. Moreover, the extremal values on an outgoing boundary of size two can be computed from the incoming extremal values, the selected bag vertices, and the precomputed boundary distances.
\end{lemma}

\begin{proof}
Subtracting the smaller of $d_H(x,u)$ and $d_H(x,v)$ from both distances gives the normalized vector
\[
(\max\{\xi_H(x),0\},\ \max\{-\xi_H(x),0\}),
\]
with the natural interpretation $(0,\infty)$ or $(\infty,0)$ for infinite differences. Unlike the profiles of Lemma~\ref{lem:meg-summary}, these vectors retain both internal distances whenever finite. The cross-part test~\eqref{eq:meg-cross-test} remains valid with these unfiltered normalized vectors and their corresponding offsets: an internal distance larger than the global distance cannot participate in an expression attaining the global distance. We show that whenever a witnessing pair exists in distinct parts, its vertices can be replaced by vertices realizing extremal values of their respective parts.

\paragraph{Sufficiency of extremal values.}
Consider selected vertices $x\in S_H$ and $y\in S_J$ in distinct included parts with boundaries $A_H$ and $A_J$ (singleton bag vertices are treated as before). Let $D$ be a graph used in the pair tests of Lemma~\ref{lem:meg-summary}, and suppose that $d_D(x,y)>d_G(x,y)$. By the first- and last-boundary argument from that lemma, there exist $a\in A_H$ and $c\in A_J$ for which
\[
d_G(x,y)=d_H(x,a)+d_G(a,c)+d_J(y,c),
\]
where the two internal distances are finite. Applying the same decomposition of distances using the metric $\delta_D$ on bag vertices, the strict distance increase implies, for every $i\in A_H$ and $j\in A_J$,
\begin{equation}
\label{eq:meg-extremal-anchor}
[d_H(x,i)-d_H(x,a)]+[d_J(y,j)-d_J(y,c)]+\delta_D(i,j)>d_G(a,c).
\end{equation}
If $A_H=\{u,v\}$ and $a=u$, choose a selected $x'$ with $\xi_H(x')=l_H$. Since $d_H(x,u)$ is finite and $\xi_H(x')\leq\xi_H(x)$, the distance $d_H(x',u)$ is also finite. The difference to the anchor $u$ is zero at $i=u$, and the difference at $i=v$ is $-\xi_H(x')\geq-\xi_H(x)$, so neither term involving $x$ in~\eqref{eq:meg-extremal-anchor} decreases. If $a=v$, choose $x'$ attaining $r_H$, which likewise preserves reachability of the anchor and cannot decrease either difference. For singleton boundaries, any selected representative suffices. Replacing $y$ analogously with a selected $y'$ extremal relative to its anchor $c$, all inequalities~\eqref{eq:meg-extremal-anchor} remain strict. Taking the minimum over $i,j$ therefore gives
\[
\begin{aligned}
d_D(x',y')&>d_H(x',a)+d_G(a,c)+d_J(y',c)\\
&\geq d_G(x',y'),
\end{aligned}
\]
where the last inequality follows by concatenating paths through $a,c$ in $G$. Thus an extremal pair witnesses the distance increase whenever any pair in distinct parts does. Conversely, any witnessing pair of extremal representatives is an actual selected pair. Their identities need not be stored, because their normalized vectors are determined by the extremal differences, and distinct parts contain distinct vertices. Consequently, at most two normalized vectors for each part suffice for all cross-part tests.

\paragraph{Updating the extremal values.}
Let $H$ be an included side with boundary $\{u,v\}$, and let $H'$ denote the combined outgoing side with boundary $\{w,z\}$. For $x\in S_H$, put $a_x=d_H(x,u)$, $b_x=d_H(x,v)$, and define
\[
\alpha=d_{H'}(u,w),\quad \beta=d_{H'}(v,w),\quad
\gamma=d_{H'}(u,z),\quad \eta=d_{H'}(v,z).
\]
These four distances are computed by the auxiliary graph construction of Lemma~\ref{lem:meg-summary}. By considering the first boundary vertex on a shortest path to the outgoing boundary, the new distance difference is
\[
\xi_{H'}(x)=\min\{a_x+\alpha,b_x+\beta\}-\min\{a_x+\gamma,b_x+\eta\}.
\]
If $u$ and $v$ belong to different components of $H$, each selected vertex reaches exactly one of them, and the only possible old normalized vectors are $(0,\infty)$ and $(\infty,0)$, both captured by the extrema whenever realized. Each vector determines the new normalized vector by the displayed formula, using a common finite offset and never subtracting infinity from infinity (each vertex reaches at least one outgoing boundary vertex). If $u$ and $v$ are connected in $H$, then both $a_x$ and $b_x$ are finite for every $x\in S_H$, and they remain connected in $H'$. If an outgoing boundary vertex is unreachable from this component, all selected vertices of $H$ have the same infinite outgoing difference. Otherwise, all four coefficients are finite, and the outgoing difference is the function
\[
g(\xi)=\min\{\xi+\alpha,\beta\}-\min\{\xi+\gamma,\eta\},\qquad \xi=\xi_H(x).
\]
Its breakpoints are $\beta-\alpha$ and $\eta-\gamma$. Outside the interval between the two breakpoints, $g$ is constant. Between them, it has slope $-1$ if $\beta-\alpha<\eta-\gamma$ and slope $+1$ in the reverse case; if they coincide it is constant throughout. Thus $g$ is monotone, and the minimum and maximum over realized values of $\xi$ are attained at one of $l_H,r_H$, even if the set of realized values contains gaps. This proves that the extremal contributions of $S_H$ are determined by the two old extrema. Empty parts contribute nothing, and a part with a singleton boundary, or a selected singleton bag vertex outside the outgoing boundary, has just one normalized vector. Taking the minimum and maximum over all included parts therefore computes the outgoing extrema. When the outgoing boundary is a singleton, it suffices to check whether any internal vertex is selected. The same-part bits $B_H(R)$ are computed by the outgoing procedure of Lemma~\ref{lem:meg-summary}, replacing its cross-part test by the extremal test just established.
\end{proof}

To apply Lemma~\ref{lem:meg-extrema}, we need a tree decomposition of width two whose boundaries all have size at most two and whose nodes have degree at most three. Simply introducing copies of three-vertex bags would violate the former condition. We therefore refine the decomposition construction of Theorem~\ref{thm:meg-local}, grouping all incident neighbors rather than only the children, and using copies of bags of size at most two. This reduces the number of combinations of incoming descriptions at a bag while preserving the boundary-size restriction.

\begin{theorem}
\label{thm:meg-tw-two}
\textsc{Budgeted Maximum Monitoring Edge-Geodetic Set} on graphs of treewidth at most two can be solved exactly using $O(n^7(b+1)^2)$ arithmetic operations.
\end{theorem}

\begin{proof}
We first construct the required decomposition. Obtain a width-at-most-two decomposition $(T,\mathcal{X})$ with $O(n)$ bags using the fixed-width treewidth algorithm~\cite{meg-bodlaender}, and contract each edge whose bag on one end is contained in the bag on the other, retaining the larger bag. The connectedness condition is preserved, and every remaining intersection is a proper subset of both adjacent bags, of size at most two. For each original bag $X_i$ of size three, assign every neighbor $j$ of $i$ to one of its three two-element subsets containing $X_i\cap X_j$. For each nonempty group assigned to a subset $A$, construct a binary tree of copies of $A$ with one leaf for every member of that group, and connect its root to $X_i$. For an original bag of size at most two, use the same construction with a single group and copies of $X_i$. Perform these replacements simultaneously for all original nodes; for each original edge $ij$, join the two leaves corresponding to $j$ at $i$ and $i$ at $j$, and remove $ij$. Denote the resulting decomposition by $(T',\mathcal{X}')$. Contracting each original node together with its added binary trees recovers $T$, so $T'$ is a tree. Every original bag is retained, and each original intersection is contained in every bag along the path replacing its tree edge. As all new bags are subsets of their associated original bags, the connectedness condition follows from that of the original decomposition. Every new bag has size at most two, every original bag has at most three groups, and every new node has degree at most three, giving width at most two, boundaries of size at most two, and $\Delta(T')\leq 3$. Finally, the number of introduced bags is $O(\sum_i d_T(i))=O(n)$.

We use the dynamic programming framework of Theorem~\ref{thm:meg-local} on $T'$, changing only the description of an incident side. For a boundary $A=\{u,v\}$, retain the emptiness bit, the two extrema $l_H,r_H$ if nonempty, and the two bits $B_H(R)$ corresponding to $R=\emptyset$ and $R=\{\{u,v\}\}$. For singleton boundaries the description has constant size. By Lemma~\ref{lem:meg-extrema}, the extrema suffice to determine if a pair in distinct parts loses its globally shortest paths and to compute the outgoing extrema. For pairs in the same part, the bits $B_H(R)$ retain their interpretation from Lemma~\ref{lem:meg-summary}; outgoing bits are computed by its combination procedure using the extremal test for distinct parts. Thus all local operations required in Theorem~\ref{thm:meg-local} are available with the modified descriptions. Its recurrence, cost and profit accounting, and induction proving the consistency of directed descriptions apply without modification.

For the running time, every finite distance difference is an integer in $\{-(n-1),\ldots,n-1\}$, with two additional infinite values. Each side therefore has $O(n^2)$ possible descriptions, including the constant number of bits. Since every bag has at most three incident sides, there are $O((n^2)^3)=O(n^6)$ combinations of incoming descriptions; there are at most eight possible selected subsets of the bag. For each such combination, all outgoing descriptions, the monitored edges assigned to the bag, and the cost charged there are computed in a constant number of arithmetic operations after distance preprocessing. In particular, outgoing descriptions are not independently enumerated. Every bag admits a constant number of child-budget convolutions, requiring $O((b+1)^2)$ arithmetic operations for all budgets. Thus each bag requires $O(n^6(b+1)^2)$ operations and the $O(n)$ bags yield $O(n^7(b+1)^2)$ operations overall. Computing the fixed-width decomposition and precomputing the global and directed-side distances can be done within this bound, for example by breadth-first searches in the original graph and its directed sides. This proves the theorem.
\end{proof}

Theorem~\ref{thm:meg-tw-two} removes the chordality restriction for all graphs of treewidth at most two. When all costs are one, it gives a polynomial-time algorithm even with arbitrary nonnegative profits. In particular, it determines the classical \textsc{minimum MEG-set} number on partial $2$-trees, providing a tractable case within the broader investigation of MEG-set on graphs of bounded treewidth~\cite{meg-foucaud}. The following corollary makes this implication explicit.

\begin{corollary}
\label{cor:classical}
On graphs of treewidth at most two, \textsc{Budgeted Maximum Monitoring Edge-Geodetic Set} with unit vertex costs and arbitrary nonnegative edge profits can be in $O(n^7)$.
\end{corollary}

\begin{proof}
For unit vertex costs, replacing $b$ by $\min\{b,n\}$ in
Theorem~7 yields a polynomial-time algorithm for arbitrary
nonnegative edge profits. To compute a minimum MEG-set,
we modify the dynamic program of Theorem~7 by eliminating
the budget dimension. For each structural state
$D_i[Z,\sigma,\tau]$, we store the minimum number of
selected vertices charged within the subtree rooted at
$i$, subject to every edge assigned to a bag of that
subtree being monitored. We discard every transition
that leaves an edge assigned to the current bag
unmonitored. For each remaining transition, we add the
number of selected vertices charged at the current bag
to the minimum values of the corresponding child states
and minimize over all compatible structural choices.

The correctness follows from the consistency argument
of Theorem~5, since the structural descriptions and
monitoring tests are independent of the budget dimension.
Every edge is assigned to exactly one bag and every
selected vertex is charged exactly once. Consequently,
the minimum value attained at the root equals the
minimum cardinality of an MEG-set. Each bag admits
$O(n^6)$ combinations of incoming descriptions, and
each combination requires only a constant number of
arithmetic operations in the absence of budget
convolutions. Since the decomposition contains $O(n)$
bags, the algorithm uses $O(n^7)$ arithmetic operations.
\end{proof}

\subsection{Approximation Algorithms}

The exact algorithms above have a pseudo-polynomial dependence on the budget. Since the weighted problem is NP-hard even on stars, an exact algorithm polynomial in the binary input size on this class would imply $\mathrm{P}=\mathrm{NP}$. We eliminate this dependence at the expense of a $(1-\varepsilon)$ approximation guarantee by adapting the classical profit-scaling technique for \textsc{Knapsack}~\cite{ibarra1975fast}. A difficulty specific to our problem is that an edge of maximum profit may not be monitored by any feasible solution, so its profit need not be a lower bound on the optimum. Moreover, removing an unmonitorable edge can alter shortest paths and monitoring relationships. We address these issues by identifying individually feasible edges and setting the profits of the other edges to zero without modifying the underlying graph. The exact dynamic programs can then use scaled profit indices instead of budget indices, while retaining precisely the same structural transitions.

\begin{theorem}
\label{thm:meg-scaling}
\textsc{Budgeted Maximum Monitoring Edge-Geodetic Set} admits an FPTAS on graphs of treewidth at most two. More generally, for any $0<\varepsilon<1$, a feasible solution of profit at least $(1-\varepsilon)\OPT$ can be computed in $f(\mathrm{tw},\ell)|I|^{O(1)}(1/\varepsilon)^{O(1)}$ time, for some computable function $f$.
\end{theorem}

\begin{proof}
Call an edge $e$ feasible if there are distinct vertices $x,y$ with $c(x)+c(y)\leq b$ and $d_{G-e}(x,y)>d_G(x,y)$. By nonnegativity of vertex costs, this is equivalent to $e$ being monitored by at least one feasible solution: any monitoring pair in a feasible solution is itself feasible, and conversely the witnessing pair forms a feasible solution. Thus the set $F$ of feasible edges is computable in polynomial time using distance matrices for $G$ and each $G-e$. Set $p(e)=0$ for $e\notin F$, retaining all edges of $G$, so the profit of every feasible solution remains unchanged. If $F$ is empty or all feasible edge profits are zero, the empty set is optimal. Otherwise, let $p^\star=\max_{e\in F}p(e)>0$. Some feasible solution monitors an edge of this profit, so $p^\star\leq\OPT$. Choosing $\alpha=\varepsilon p^\star/m$, define the scaled profits $\widehat{p}(e)=\lfloor p(e)/\alpha\rfloor$ and let $q_{\max}=\sum_{e\in E(G)}\widehat{p}(e)$. Every scaled profit is at most $m/\varepsilon$, and hence $q_{\max}\leq m^2/\varepsilon$.

We adapt the recurrence of Theorem~\ref{thm:meg-local}, and consequently those of Theorems~\ref{thm:meg-chord} and~\ref{thm:meg-tw-two}, by replacing every table $D_i[Z,\sigma,\tau,s]$ with a table indexed by $q\in\{0,\ldots,q_{\max}\}$, whose value is the minimum cost charged within the subtree subject to the same structural conditions and exactly $q$ units of scaled profit. Infeasible entries have value $+\infty$. For a fixed compatible combination of structural choices, the local cost is added to the value and the local scaled monitored-edge profit is added to the index. Child tables are combined by min-plus convolution, $D[q]=\min_{0\leq j\leq q}\{D_1[j]+D_2[q-j]\}$. Taking the minimum over compatible choices completes the recurrence. Its correctness follows directly from the structural correctness proof of Theorem~\ref{thm:meg-local}: neither the directed descriptions nor the edge-monitoring tests depend on costs, budget indices, or profit values, and every charged cost and monitored-edge profit is counted exactly once. At the root, choose the largest scaled profit index whose minimum cost is at most $b$, and recover its selected set $\widehat{S}$. Thus $\widehat{S}$ maximizes scaled profit among feasible solutions.

Let $S^\star$ be an optimal solution for the original instance. For every edge, the scaling satisfies $\alpha\widehat{p}(e)\leq p(e)<\alpha\widehat{p}(e)+\alpha$. Since at most $m$ edges are monitored by any solution, and $\widehat{S}$ maximizes the scaled profit among feasible solutions, we obtain
\[
\begin{aligned}
p(M_G(\widehat{S}))
&\geq\alpha\widehat{p}(M_G(\widehat{S}))\\
&\geq\alpha\widehat{p}(M_G(S^\star))\\
&\geq\OPT-m\alpha\\
&=\OPT-\varepsilon p^\star\\
&\geq(1-\varepsilon)\OPT.
\end{aligned}
\]
The profits set to zero earlier do not change the objective value of either feasible solution. Finally, replacing the budget index by the scaled profit index replaces each budget convolution by one of size $q_{\max}+1$. Consequently, on graphs of treewidth at most two the running time is $O(n^7(q_{\max}+1)^2)$ arithmetic operations after polynomial preprocessing, and $q_{\max}=O(m^2/\varepsilon)$ gives polynomial dependence on $n$ and $1/\varepsilon$. Similarly, Lemma~\ref{lem:meg-chord-bags} and Theorem~\ref{thm:meg-local} give running time $f(\mathrm{tw},\ell)(q_{\max}+1)^2|I|^{O(1)}$. All numerical entries have polynomial binary encoding length; the scaling can be computed exactly using rational arithmetic for rational $\varepsilon$. This gives the FPTAS for treewidth at most two and the stated parameterized approximation scheme for treewidth plus chordality.
\end{proof}
\section{Conclusion}
\label{sec:conclusion}

We studied \textsc{Budgeted Maximum Monitoring Edge-Geodetic Set} and established W[1]-hardness for the budget on split graphs of diameter two and on graphs of maximum degree three, even with unit costs and profits. The problem is W[1]-hard for the combined parameter $\mathrm{fvs}+\mathrm{pw}+b$, and hence for $\mathrm{tw}+b$. We also established W[1]-hardness of classical \textsc{Monitoring Edge-Geodetic Set} parameterized by treewidth alone. On the positive side, for arbitrary costs and profits, the budgeted problem admits exact pseudo-FPT algorithms and an FPT approximation scheme for the combined parameter treewidth and chordality. For treewidth at most two, we obtain an exact pseudo-polynomial algorithm and an FPTAS; in particular, the unit-cost budgeted problem and classical MEG-set are polynomial-time solvable on this class.

Our results leave open whether the unit-cost, unit-profit budgeted problem and classical MEG-set admit XP algorithms parameterized by treewidth, or whether NP-hardness already holds at some fixed treewidth $t\geq3$. 
\bibliographystyle{splncs04}
\bibliography{ref}


\end{document}